\RequirePackage{fix-cm}
\documentclass[10pt]{article}%
\usepackage[a4paper,top=2.2cm,bottom=2.2cm,left=2.5cm,right=2.5cm]{geometry} % [Standard with Font 10]
\usepackage{setspace}
\usepackage{amsmath}%
\usepackage{amsthm}%
\usepackage{amsfonts}%
\usepackage{amssymb}%
\usepackage{braket}					% to get set notation, e.g. $ A = \Set { x | x \in X } $
\usepackage{mathtools}
\usepackage{thmtools}
\usepackage{enumitem}
\setlistdepth{12}
\renewlist{itemize}{itemize}{12}
\setlist[itemize,1]{label=\textbullet}
\setlist[itemize,2]{label=\textendash}
\setlist[itemize,3]{label=\textasteriskcentered}
\setlist[itemize,4]{label=\textperiodcentered}
\setlist[itemize,5]{label=\textbullet}
\setlist[itemize,6]{label=\textemdash}
\setlist[itemize,7]{label=\textendash}
\setlist[itemize,8]{label=\textasteriskcentered}
\setlist[itemize,9]{label=\textperiodcentered}
\setlist[itemize,10]{label=\textendash}
\setlist[itemize,11]{label=\textasteriskcentered}
\setlist[itemize,12]{label=\textperiodcentered}
\renewlist{enumerate}{enumerate}{12}

\setlist[enumerate]{
    topsep=6pt,
    partopsep=0pt,
    parsep=0pt
}

\setlist[itemize]{
    topsep=6pt,
    partopsep=0pt,
    parsep=0pt
}
\usepackage{xcolor}%
\usepackage{graphicx}%
\usepackage{bm}%					% to get boldface greek symbol \bm{}
\usepackage{tikz}%
\usetikzlibrary{calc,positioning,automata}%
\usetikzlibrary{cd}%
\usepackage{float}%
\usepackage{etoolbox}
\usepackage{changepage}
\usepackage{upgreek}
\usepackage{nccmath}    % to use \useshortskip
\usepackage{booktabs}
\usepackage{tabularx}

\mathchardef\mhyphen="2D

\usepackage{xfrac}

\usepackage{xparse,hhline,array,multirow}

\newcommand\doubleactivetilde{~~} % hhline wants ~ to mean 'column with no line'

\ExplSyntaxOn

\seq_new:N \l_cfr_game_body_seq
\seq_new:N \l_cfr_game_first_seq
\tl_new:N \l_cfr_game_first_tl
\dim_new:N \l__cfr_game_dim
\cs_generate_variant:Nn \seq_set_split:Nnn { NnV }

\cs_new_protected:Nn \__cfr_game_first:n
 {
  & \multicolumn{1}{c}{#1}
 }

\NewDocumentEnvironment{game}{mmooob}
 {% #1 = number of rows, #2 = number of columns (besides the label column)
  \seq_set_split:Nnn \l_cfr_game_body_seq { \\ } { #6 }
  \seq_pop_right:NN \l_cfr_game_body_seq \l_tmpa_tl
  \tl_if_empty:NF \l_tmpa_tl { \seq_put_right:NV \l_cfr_game_body_seq \l_tmpa_tl }
  \seq_pop_left:NN \l_cfr_game_body_seq \l_cfr_game_first_tl
  \seq_set_split:NnV \l_cfr_game_first_seq { & } \l_cfr_game_first_tl
  \seq_pop_left:NN \l_cfr_game_first_seq \l_tmpa_tl
  \__cfr_game_equalize_columns:
  \begin{tabular}{@{}c@{}r|*{#2}{w{c}{\l__cfr_game_dim}|}}
  \IfValueT{#4}{\multicolumn{2}{@{}c}{} & \multicolumn{#2}{c}{#4} \\}
  \multicolumn{2}{c}{} \seq_map_function:NN \l_cfr_game_first_seq \__cfr_game_first:n \\
  \exp_args:No \hhline{\doubleactivetilde*{#2}{|-}|}
  \IfValueTF{#3}{\multirow{#1}{*}{#3\quad}}{\multicolumn{1}{@{}c@{}}{}}
  & \seq_use:Nn \l_cfr_game_body_seq
   { \\ \exp_args:No \hhline{\doubleactivetilde*{#2}{|-}|} & } \\
  \exp_args:No \hhline{\doubleactivetilde*{#2}{|-}|}
  \IfValueT{#5}
   {
    \multicolumn{2}{c}{\rule{0pt}{1.25\normalbaselineskip}} &
    \multicolumn{#2}{c}{\makebox[0pt]{#5}} \\
   }
  \end{tabular}
}{}

\cs_new_protected:Nn \__cfr_game_equalize_columns:
 {
  \dim_zero:N \l__cfr_game_dim
  \seq_map_function:NN \l_cfr_game_first_seq \__cfr_game_measure_cell:n
  \seq_map_inline:Nn \l_cfr_game_body_seq
   {
    \__cfr_game_measure_columns:n { ##1 }
   }
 }
\cs_new_protected:Nn \__cfr_game_measure_columns:n
 {
  \seq_set_split:Nnn \l_tmpa_seq { & } { #1 }
  \seq_indexed_map_inline:Nn \l_tmpa_seq
   {
    \int_compare:nT { ##1 > 1 }
     {
      \__cfr_game_measure_cell:n { ##2 }
     }
   }
 }
\cs_new_protected:Nn \__cfr_game_measure_cell:n
 {
  \hbox_set:Nn \l_tmpa_box { #1 }
  \dim_set:Nn \l__cfr_game_dim { \dim_max:nn { \l__cfr_game_dim } { \box_wd:N \l_tmpa_box } }
 }
\ExplSyntaxOff
\usepackage{natbib}          
\usepackage[english]{babel}
\usepackage[utf8]{inputenc}
\usepackage[T1]{fontenc}
\usepackage{csquotes} % \enquote{Hello} to get ``Hello''
\usepackage[left = `,%
right = ',%
leftsub = ``,%
rightsub = '']{dirtytalk} %  \say{Hello} to get `Hello'
\MakeRobust{\say}
\newcommand{\Say}{\enquote}
\usepackage{epigraph}
\makeatletter
\patchcmd{\epigraph}{\@epitext{#1}}{\itshape\@epitext{#1}}{}{}
\makeatother
\usepackage{titlesec}
\titleformat{\section}
  {\normalfont\sc\centering}
  {\thesection}{1em}{}
\titleformat{\subsection}
  {\normalfont\centering}
  {\normalfont\sc\centering\thesubsection}{1em}{}{}
\titleformat{\subsubsection}
  {\normalfont\slshape\centering}
  {\normalfont\sc\centering\thesubsubsection}{1em}{}{}
\titleformat{\paragraph}[runin]
{\normalfont\slshape\normalsize}{\theparagraph}{1em}{}[.]
\makeatletter
\g@addto@macro\@floatboxreset\centering
\makeatother
\makeatletter
\def\bbordermatrix#1{\begingroup \m@th
  \@tempdima 4.75\p@
  \setbox\z@\vbox{%
    \def\cr{\crcr\noalign{\kern2\p@\global\let\cr\endline}}%
    \ialign{$##$\hfil\kern2\p@\kern\@tempdima&\thinspace\hfil$##$\hfil
      &&\quad\hfil$##$\hfil\crcr
      \omit\strut\hfil\crcr\noalign{\kern-\baselineskip}%
      #1\crcr\omit\strut\cr}}%
  \setbox\tw@\vbox{\unvcopy\z@\global\setbox\@ne\lastbox}%
  \setbox\tw@\hbox{\unhbox\@ne\unskip\global\setbox\@ne\lastbox}%
  \setbox\tw@\hbox{$\kern\wd\@ne\kern-\@tempdima\left[\kern-\wd\@ne
    \global\setbox\@ne\vbox{\box\@ne\kern2\p@}%
    \vcenter{\kern-\ht\@ne\unvbox\z@\kern-\baselineskip}\,\right]$}%
  \null\;\vbox{\kern\ht\@ne\box\tw@}\endgroup}
\makeatother
\makeatletter
\newcommand{\mathleft}{\@fleqntrue}
\newcommand{\mathcenter}{\@fleqnfalse}
\makeatother
\DeclareMathOperator{\marg}{marg}
\DeclareMathOperator{\supp}{supp}

\makeatletter
\def\th@plain{%
  \thm@notefont{}% same as heading font
  \itshape % body font
}
\def\th@definition{%
  \thm@notefont{}% same as heading font
  \normalfont % body font
}
\makeatother
\numberwithin{equation}{section}
\newcommand{\Naturals}{\mathbb{N}}

\newcommand{\Reals}{\mathbb{R}}

\newcommand{\defined}{:=}
\newcolumntype{L}[1]{>{\raggedright\arraybackslash}p{#1}}
\newcolumntype{Y}{>{\raggedright\arraybackslash}X}
\newcommand{\Agents}{I}
\newcommand{\Ann}{a}
\newcommand{\Bob}{b}
\newcommand{\Nature}{0}
\newcommand{\ArbSet}{X}
\newcommand{\SNatures}{\Theta_{\Nature}}
\newcommand{\snature}{\theta_{\Nature}}
\newcommand{\States}{\Omega}
\newcommand{\state}{\omega}
\newcommand{\realizedstate}{\overline{\state}}
\newcommand{\Hiers}{H}
\newcommand{\hierfun}{h}
\newcommand{\UStates}{\States^{*}}
\newcommand{\UTypes}{T^{*}}
\newcommand{\statefun}{\vartheta}
\newcommand{\Types}{T}
\newcommand{\type}{t}
\newcommand{\typehom}[2]{P_{#1}^{#2}}
\newcommand{\belhom}{\beta}
\newcommand{\ADStates}{\Omega}
\newcommand{\Naive}{\mathbf N}
\newcommand{\Core}{\mathbf C}
\newcommand{\cprior}{\pi}
\newcommand{\Bel}{\mathbb{B}}
\newcommand{\CB}{\mathbb{CB}}
\newcommand{\ac}{\mathsf{ac}}
\newcommand{\Partition}{\Pi}
\newcommand{\rain}{\mathrm r}
\newcommand{\sun}{\mathrm n}
\newcommand{\EV}{\mathbb E}
\newcommand{\ind}{\mathbf 1}
\newcommand{\Closure}{\mathsf{C}}
\newcommand{\BCStates}{B}
\def\SetVertic{\egroup\;\hspace{-0.1cm}\middle|\hspace{-0.1cm}\;\bgroup}
{\catcode`\|=\active
  \xdef\Sets{\protect\expandafter\noexpand\csname Sets \endcsname}
  \expandafter\gdef\csname Sets \endcsname#1%
  	{\hspace{-0.05cm}\left\{\hspace{-0.08cm}%
     		\:{
     			\mathcode`\|32768\let|\SetVertic
     		#1}
     		\:\hspace{-0.08cm}\right\}}
}

{\catcode`\|=\active
  \xdef\Round{\protect\expandafter\noexpand\csname Round \endcsname}
  \expandafter\gdef\csname Round \endcsname#1{\left(%
     \:{
     \mathcode`\|32768\let|\SetVertic
     #1}\:\right)}
}

{\catcode`\|=\active
  \xdef\Rounds{\protect\expandafter\noexpand\csname Rounds \endcsname}
  \expandafter\gdef\csname Rounds \endcsname#1%
  	{\hspace{-0.05cm}\left(\hspace{-0.08cm}%
     		\:{
     			\mathcode`\|32768\let|\SetVertic
     		#1}
     		\:\hspace{-0.08cm}\right)}
}

{\catcode`\|=\active
  \xdef\Square{\protect\expandafter\noexpand\csname Square \endcsname}
  \expandafter\gdef\csname Square \endcsname#1{\left[%
     \:{
     \mathcode`\|32768\let|\SetVertic
     #1}\:\right]}
}

{\catcode`\|=\active
  \xdef\Squares{\protect\expandafter\noexpand\csname Squares \endcsname}
  \expandafter\gdef\csname Squares \endcsname#1%
  	{\hspace{-0.05cm}\left[\hspace{-0.08cm}%
     		\:{
     			\mathcode`\|32768\let|\SetVertic
     		#1}
     		\:\hspace{-0.08cm}\right]}
}

{\catcode`\|=\active
  \xdef\Angle{\protect\expandafter\noexpand\csname Angle \endcsname}
  \expandafter\gdef\csname Angle \endcsname#1{\left\langle%
     \:{
     \mathcode`\|32768\let|\SetVertic
     #1}\:\right\rangle}
}

{\catcode`\|=\active
  \xdef\Angles{\protect\expandafter\noexpand\csname Angles \endcsname}
  \expandafter\gdef\csname Angles \endcsname#1%
  	{\hspace{-0.05cm}\left\langle\hspace{-0.08cm}%
     		\:{
     			\mathcode`\|32768\let|\SetVertic
     		#1}
     		\:\hspace{-0.08cm}\right\rangle}
}
\usepackage{varioref}
\usepackage[pagebackref,hypertexnames=false]{hyperref}
\usepackage[noabbrev,nameinlink]{cleveref}
\Crefname{paragraph}{Section}{Sections}
\definecolor{egtgreen}{RGB}{75, 155, 8}
\definecolor{egtpurple}{RGB}{10, 33, 128}
\definecolor{egtred}{RGB}{103, 25, 15}
\definecolor{burgundy}{rgb}{0.5, 0.0, 0.13}
\definecolor{cyanp}{RGB}{45,129,173}
\hypersetup{colorlinks=true,linkcolor={egtred},citecolor=green!50!black,bookmarksnumbered=true}
\hypersetup{%
  pdfcreator={},
  pdfsubject={},%
  pdfproducer={},%
pdfinfo={%
  Title={Dialogues and Bets under Misalignment},%
  Author={Pierfrancesco Guarino and Gabriel Ziegler},%
  ModDate={ },%
  CreationDate={ }%
}%
}
\newcommand{\Mref}[2][cyanp]{%
\hypersetup{linkcolor=#1}%
\Cref{#2}%
\hypersetup{linkcolor=burgundy}%
}
\newcommand{\Sref}[2][burgundy]{%
\hypersetup{linkcolor=#1}%
\Cref{#2}%
\hypersetup{linkcolor=burgundy}%
}
\usepackage{xpatch}\xpatchbibmacro{pageref}{parens}{brackets}{}{}
\makeatletter
\patchcmd{\BR@backref}{\newblock}{\newblock[}{}{}
\patchcmd{\BR@backref}{\par}{]\par}{}{}
\makeatother
\theoremstyle{plain}
\newtheorem{theorem}{Theorem}
\newtheorem{definition}{Definition}[section]
\newtheorem{proposition}[theorem]{Proposition}
\newtheorem{lemma}{Lemma}[section]
\newtheorem{corollary}[theorem]{Corollary}

\theoremstyle{definition}
\theoremstyle{remark}
\newtheoremstyle{named}{}{}{\itshape}{}{\bfseries}{.}{.5em}{\thmnote{#3}}
\theoremstyle{named}

\makeatletter
\newtheoremstyle{axioms}{}{}{\itshape}{}{\bfseries}{.}{.5em}%
{#1 \thmnumber{#2} \@ifnotempty{#3}{ (\thmnote{#3})}}
\declaretheorem[numbered=yes, style=definition, name=Example, qed=$\diamond$]{example}
\renewcommand\thmcontinues[1]{Continued}
\makeatletter
\def\thm@space@setup{%
  \thm@preskip=0.5cm %plus 0.5cm %minus 2cm
  \thm@postskip=\thm@preskip % or whatever, if you don't want them to be equal
}
\makeatother
\makeatletter
\newtheoremstyle{case}
  {5pt}% space before
  {5pt}% space after
  {\addtolength{\@totalleftmargin}{0em}
   \addtolength{\linewidth}{-1em}
   \parshape 1 1em \linewidth}% body font
  {}% indent
  {\normalfont}% header font
  {.}% punctuation
  {.5em}% after theorem header
  {}% header specification (empty for default)
\makeatother

\theoremstyle{case}

\AtEndEnvironment{proof}{\setcounter{step}{0}}
\AtEndEnvironment{proof}{\setcounter{Cases}{0}}
\newlength{\claimblockindent}
\makeatletter
\newcommand{\claimblockgeometry}{%
  \advance\@totalleftmargin by \claimblockindent
  \advance\linewidth by -2\claimblockindent
  \parshape 1 \@totalleftmargin \linewidth
  \parindent=0pt%
}
\makeatother

\newtheoremstyle{myclaimstyle} % name
    {\topsep}                    % Space above
    {\topsep}                    % Space below
    {\itshape\claimblockgeometry} % Body font
    {\parindent}                 % Indent amount
    {\itshape}                   % Theorem head font
    {.}                          % Punctuation after theorem head
    {.5em}                       % Space after theorem head
    {\thmname{#1}\thmnumber{~\ensuremath{#2}}\thmnote{ (#3)}}  % Theorem head spec: number typeset in math mode

\theoremstyle{myclaimstyle}

\AtBeginEnvironment{proof}{\setcounter{claim}{0}\setcounter{proofclaim}{0}}
\declaretheoremstyle[
  spaceabove=3pt, spacebelow=6pt,
  headfont=\normalfont\itshape,
  notefont=\mdseries,
  bodyfont=\normalfont,
  postheadspace=.5em
]{innerproof}

\renewcommand\thmcontinues[1]{}

\declaretheoremstyle[
  spaceabove=3pt, spacebelow=6pt,
  headfont=\normalfont\itshape,
  notefont=\mdseries,
  bodyfont=\normalfont\claimblockgeometry,
  headindent=\parindent,
  postheadspace=.5em
]{proofclaimstyle}

\renewcommand\thmcontinues[1]{}
\makeatletter
\AfterEndEnvironment{proofclaim}{\@afterindentfalse\@afterheading}
\makeatother
\usepackage{datetime}
\makeatletter
\newcommand\Romanmonth{\@Roman{\month}}
\makeatother
\newdateformat{mydate}{\THEDAY.\Romanmonth.\THEYEAR}
\title{\vspace{-1.3cm}Dialogues and Bets under Misalignment%
\thanks{Part of this project was contained in a superseded version of \cite{Guarino_Ziegler_2025} under a different formalism. We thank Mikl\'os Pint\'er for helpful conversations on the topic. All errors are our own.}%
\\ 
}
\author{%
Pierfrancesco Guarino\thanks{%
University of Udine (Department of Economics and Statistics -- DIES). %
\textit{E-mails:} \texttt{pf.guarino@hotmail.com} \& %
\texttt{pierfrancesco.guarino@uniud.it}.}
{\ \& }%
Gabriel Ziegler\thanks{%
Freie Universit\"at Berlin (Department of Economics) \& Berlin School of Economics. %
\textit{E-mail:} \texttt{gabriel.ziegler@fu-berlin.de}.}%
}
\date{\mydate\today}
\begin{document}

%\onehalfspacing 	% with \usepackage{setspace}, leaves footnote with 1 line

\renewcommand\thmcontinues[1]{Continued}

\maketitle

\begin{abstract}
\noindent Maintaining the common prior assumption, we study agreement, dialogues, and betting under misalignment, where by misalignment we mean that an agent assigns positive probability to another agent holding a hierarchy of beliefs that the latter cannot hold. In Aumann's agreement theorem, the probabilities that two agents assign to an event are common knowledge. By assuming instead that each agent is certain that her \emph{own} assessment is common belief, we show that the agents agree on every event satisfying this condition if and only if the common-knowledge cells of their types in their respective views intersect. If the agents communicate their assessments to one another, we show that in a finite model it suffices for eventual agreement that \emph{one} agent assigns positive probability to every history of announcements she observes; the agents may even come to agree on the value of a claim while disagreeing about whose information led them to revise their valuations. Finally, each agent may expect to gain from the same zero-sum bet and be certain that her own strict expected gain is common belief. However, if each agent is certain that their \emph{joint} willingness to bet is common belief, all agents must be indifferent to the bet.
\end{abstract}

\bigskip



\tableofcontents

\clearpage

\epigraph{\Say{Ma se è tutto qui il male! Nelle parole! Abbiamo tutti dentro un mondo di cose; ciascuno un suo mondo di cose! E come possiamo intenderci, signore, se nelle parole ch'io dico metto il senso e il valore delle cose come sono dentro di me; mentre chi le ascolta, inevitabilmente le assume col senso e col valore che hanno per sé, del mondo com'egli l'ha dentro? Crediamo di intenderci; non ci intendiamo mai!}\footnotemark}{Luigi Pirandello, \emph{Sei Personaggi in Cerca d'Autore} (1921)}
\footnotetext{In Edward Storer's translation of \cite[Act~I, p.~16]{Pirandello_1922}, \emph{\Say{But don't you see that the whole trouble lies here. In words, words. Each one of us has within him a whole world of things, each man of us his own special world. And how can we ever come to an understanding if I put in the words I utter the sense and value of things as I see them; while you who listen to me must inevitably translate them according to the conception of things each one of you has within himself. We think we understand each other, but we never really do.}}}

%%%%%%%%%%%%%%%%%%%%%%%%%%%%%%%%%%%%%%
%%%%%%%%%%%%%%%%%%%%%%%%%%%%%%%%%%%%%%
%%%%%%%%%%%%%%%%%%%%%%%%%%%%%%%%%%%%%%
%%%%%%%%%%%%%%%%%%%%%%%%%%%%%%%%%%%%%%
%%%%%%%%%%%%%%%%%%%%%%%%%%%%%%%%%%%%%%
%%%%%%%% SECTION %%%%%%%%%%%%%%%%%%%%%
%%%%%%%%%%%%%%%%%%%%%%%%%%%%%%%%%%%%%%
%%%%%%%%%%%%%%%%%%%%%%%%%%%%%%%%%%%%%%
%%%%%%%%%%%%%%%%%%%%%%%%%%%%%%%%%%%%%%
%%%%%%%%%%%%%%%%%%%%%%%%%%%%%%%%%%%%%%
%%%%%%%%%%%%%%%%%%%%%%%%%%%%%%%%%%%%%%
\section{Introduction}
\label{sec:introduction}

%%%%%%%%%%%%%%%%%%%%%%%%%%%%%%%%%%%%%%
%%%%%%%%%%%%%%%%%%%%%%%%%%%%%%%%%%%%%%
%%%%%%%%%%%%%%%%%%%%%%%%%%%%%%%%%%%%%%
%%%%%%%%% SUB-Section %%%%%%%%%%%%%%%%
%%%%%%%%%%%%%%%%%%%%%%%%%%%%%%%%%%%%%%
%%%%%%%%%%%%%%%%%%%%%%%%%%%%%%%%%%%%%%
%%%%%%%%%%%%%%%%%%%%%%%%%%%%%%%%%%%%%%
\subsection{Motivation \& Results}
\label{subsec:motivation_results}

In his agreement theorem, \citet{Aumann_1976} shows that two agents with a common prior cannot agree to disagree, that is, if the probabilities they assign to an event are common knowledge, these probabilities coincide. Now, if we suppose the two agents do disagree, two questions arise naturally: will they eventually agree if they tell one another the probabilities they assign to the event?\footnote{See \citet{Geanakoplos_Polemarchakis_1982}.} Given the difference in their assessments and that they may also be willing to take opposite sides of a bet, can either of them expect to gain if their willingness to bet is common knowledge?\footnote{See \cite{Sebenius_Geanakoplos_1983}, where a closely related question concerns the possibility of speculative trade as in \cite{Milgrom_Stokey_1982}.}

In order to assess these questions, consider, for instance, a claim paying $1$ unit if it rains in Paris tomorrow and nothing otherwise. Ann is certain, i.e., assigns probability $1$, that it will rain, whereas Bob assigns probability $\sfrac{1}{2}$ to rain. At a price of $\sfrac{3}{4}$, Ann would like to buy the claim and Bob would like to sell it. Suppose, however, that Bob is certain that Ann's forecast is correct, i.e., that she is certain of rain if it rains and certain of dry weather otherwise. Upon hearing Ann assign probability $1$ to rain, Bob would revise his probability to $1$ and would no longer be willing to sell. In fact, all Bob needs to learn is that Ann is willing to buy at $\sfrac{3}{4}$.\footnote{In Bob's assessment, Ann reports $1$ if it rains and $0$ otherwise, with her buying at $\sfrac{3}{4}$ only in the former case, where we take the price as given and evaluate a trade by its expected transfer.} For this argument to go through, it matters what Bob believes about Ann's information. In particular, Bob allowed for the possibility that Ann would want to buy: had he been certain that she would turn down his offer, Bayes' rule would have been silent about how to revise his assessment upon learning that she accepts. Thus, to what extent do the conclusions concerning agreement and betting depend on how agents respond to such surprises?

In this paper, we study the implications of the agreement theorem for dialogues and betting when we maintain the common prior assumption allowing at the same time for \emph{misalignment}. Following \citet{Guarino_Ziegler_2026a}, we specify for each agent the hierarchies of beliefs she can hold, where a hierarchy describes the agent's belief about Nature, her belief about the other agents' beliefs about Nature, and so on, with misalignment arising if an agent assigns positive probability to another agent holding beliefs which, up to some finite order, are inconsistent with every hierarchy the latter can hold.\footnote{In \citet{Guarino_Ziegler_2026a}, we ask what follows when the structure of interactive beliefs ceases to be transparent to the agents.} Thus, given that we refer to an infinite hierarchy as a \emph{type} and to the types we admit for an agent as her \emph{real types}, as shown in \citet{Guarino_Ziegler_2026a}, misalignment is equivalent to some real type assigning positive probability to another agent having a type outside that agent's set of real types.

To illustrate, let us change Bob's assessment and the agents' beliefs about one another. In what we shall refer to as the \Say{Paris example}: 
\begin{itemize}[leftmargin=*]
\item Ann is again certain that it will rain in Paris tomorrow and she is certain that Bob shares her assessment, certain that he expects her to give the same answer, and so on;

\item Bob, in turn, is certain that it will stay dry and attributes the same certainty to Ann at every order. 
\end{itemize}
Thus, Ann expects both forecasts to be $1$ and Bob expects both to be $0$, with Ann reporting $1$ and Bob reporting $0$ when they are asked for their forecasts. Now, Ann is actually mistaken about Bob's assessment: whether we have misalignment depends on whether Bob \emph{could} have held the beliefs Ann attributes to him. Hence, suppose that the only hierarchies we admit for Ann and Bob are the ones just described. Ann then attributes to Bob a first-order belief he cannot hold, where the presence of misalignment is apparent already at the second order of Ann's hierarchy.

Now, focusing on the Paris example, can a common prior accommodate the beliefs of Ann and Bob? Give probability $\sfrac{1}{2}$ to a state at which it rains and both agents are certain of rain at every order, and $\sfrac{1}{2}$ to a state at which it stays dry and both are certain of dry weather at every order. Conditional on Ann's type, the prior gives probability $1$ to Bob being certain of rain, whereas, conditional on Bob's type, it gives probability $1$ to Ann being certain of dry weather. Thus, the same prior\footnote{Actually, the choice of $\sfrac{1}{2}$ is not important: any strictly positive probabilities on the two states summing to $1$ give the same conditional beliefs.} reproduces both agents' beliefs: it assigns positive probability to each of their types and probability $0$ to the pair of types actually held.\footnote{This is not merely a matter of labels: if, in the Paris example, we also admitted as real the types that Ann and Bob attribute to each other, misalignment would disappear without any change in their beliefs, but we would be adding pairs of types that, by assumption, cannot occur in the interaction under study. What misalignment captures is that the agents may have ruled out every situation that can actually occur: without misalignment, some pair of real types always receives positive prior probability, whereas with misalignment every such pair can have probability $0$, as in the Paris example.}

More generally, a state specifies a realization of Nature and a type for each agent. Starting with the states to which an agent's real types assign positive probability, we include the states to which the types represented there assign positive probability, and so on, which gives an agent's \emph{view}. Thus, by proceeding analogously for every other agent, we obtain the agents' views. Now, the \emph{naive closure} consists of the states in these views together with the real states, i.e., those at which every agent's type is real, where throughout this work we assume that the naive closure is finite. Hence, we require a common prior to give every individual type represented on the naive closure positive probability and to reproduce its belief by conditioning. In particular, it must reproduce the beliefs that the agents attribute to one another: those very beliefs determine what each expects the other to learn from an announcement.

Consider first the agents' assessments before they communicate. In the Paris example, Ann is certain that it is common belief that she assigns probability $1$ to rain. As a matter of fact, Bob is certain that she assigns probability $0$ to rain. Similarly, Bob is certain that his assessment is common belief, although Ann expects him to report $1$. Hence, there is a difference between the two assessments being common belief and \emph{each agent being certain that her own assessment is common belief}. Now, suppose each agent is certain that her own assessment is common belief and start from Ann's actual type by following the beliefs she holds, the beliefs she attributes to Bob, and so on: Ann's assessment must be the same at all the states we reach and, under the common prior, these states constitute a common-knowledge cell in Ann's view, with the analogous argument applying to Bob. If the two cells intersect, there is a state at which both assessments are common knowledge on the support of the prior, from which it follows that Ann and Bob agree. The state at which we apply the agreement theorem of \citet{Aumann_1976} does not have to be the state at which we compare their assessments. Conversely, if the cells are disjoint, there is an event to which Ann assigns probability $1$ and Bob probability $0$, each being certain that her own assessment is common belief.\footnote{In Paris, the weather itself distinguishes the two cells. In general, the event in the converse may also depend on the agents' types.} The cells intersect, for instance, if the realized state is \emph{regular}, i.e., if every agent assigns positive probability to the profile of types actually held there. However, regularity can hold at some real state only if the \emph{state core}, i.e., the set of states common to all the agents' views, is nonempty, and at every real state only if all the views coincide.

Next, let the agents simultaneously announce their probabilities of rain, revise them in light of each other's announcements, announce again, and so on. We say that a history of announcements \emph{surprises} an agent if she had assigned it probability $0$, with an agent conditioning on it whenever she had assigned positive probability to that history. In the Paris example, both agents are surprised in the very first round: if each agent repeats her last forecast upon being surprised, Ann and Bob disagree forever; if both report $\sfrac{1}{2}$ instead, they agree from the second round on. Thus, what can we say about agreement independently of how the agents respond to a surprise?

It turns out that it suffices that \emph{one} agent can account for the entire dialogue, i.e., that she assigns positive probability to the history she observes at every finite round. Thus, even if Ann hears Bob make an announcement she thought he would never make, the dialogue ends in agreement provided Bob can account for everything he hears. If disagreement persists, \emph{every} agent must eventually be surprised, with this holding for any finite number of agents, without any further assumption about what they take to be common belief; at a regular state, instead, no agent is ever surprised and, under a positive common prior, the dialogue terminates in agreement. Restricting attention to two agents, we can relate initial disagreement to what happens in the course of the dialogue. Suppose again that each agent is certain that her own assessment is common belief. If Ann and Bob disagree, \emph{at least one} of them must eventually be surprised. However, what surprises them does not have to be the disagreement. In \Mref{ex:second_round_surprise}, Ann reports $\sfrac{1}{3}$ and Bob reports $\sfrac{2}{3}$, with neither of them being surprised. Upon hearing Bob, Ann raises her probability to $\sfrac{2}{3}$, whereas Bob, in turn, lowers his to $\sfrac{1}{3}$. Yet each is certain, after the first round, that the other will repeat the initial forecast. Thus, what surprises each is that the other has learned something from the first exchange.\footnote{Ann reasons that Bob could anticipate her report of $\sfrac{1}{3}$. Hence, once she has heard him report $\sfrac{2}{3}$, she is certain he will report $\sfrac{2}{3}$ again. Bob reasons analogously.}

What becomes of the no-betting result? If Ann is certain that it is common belief that \emph{both} are willing to accept a zero-sum bet, she must be indifferent to it. Thus, if each is certain that it is common belief that Ann is willing to buy and Bob is willing to sell at $\sfrac{3}{4}$, both must assign probability $\sfrac{3}{4}$ to rain. Neither need have announced a probability. On the other hand, both may expect to gain strictly from a bet, each being certain that her \emph{own} strict expected gain is common belief, although no such bet exists at a regular state. In Paris, for instance, let Ann receive $1$ unit from Bob if it rains and pay him $1$ unit otherwise: each values her side of the bet at $1$ unit and each expects the other to refuse.

Could we specify one such bet before knowing which real types will be realized? We ask that, at every real state, all agents expect to gain strictly from the same zero-sum bet and that each be certain that her own strict expected gain is common belief. Allowing transfers to depend on Nature and types, we show that such a bet exists if and only if the state core is empty.\footnote{The Paris example specifies, in addition, what each agent expects the other to do, whereas the characterization imposes no such requirement.}

How much can agents learn from one another if their views have no state in common? Consider again the claim on rain with three agents. In \Mref{ex:three_dialogue}, Ann would sell one such claim to Bob and another to Carol for $\sfrac{3}{4}$ apiece with both willing to buy. Each of the three agents is certain that her own strict expected gain is common belief and the state core is empty. Yet, after one exchange of forecasts, all three value the claim at $\sfrac{2}{3}$ and neither Bob nor Carol would buy it at the original price. Also, nobody is surprised: Ann can account for the entire dialogue, and so can Bob and Carol, where in Ann's view, Bob learns from Carol, whereas in Bob's view, he learns from Ann. More generally, we show that agreement obtains under every reporting rule following a surprise if and only if the agents can all account for one and the same dialogue, possibly at different states.

Thus, what does misalignment change with respect to dialogues and bets? Concerning dialogues, under alignment some real state has positive prior probability and there, as in \citet{Geanakoplos_Polemarchakis_1982}, no agent is ever surprised and the dialogue ends in agreement. Under misalignment, every real state can have prior probability $0$, as in the Paris example: the agents may then hear announcements they had ruled out, the common prior says nothing about how they respond, and whether they agree depends on whether at least one of them can account for the entire dialogue or on how they respond to surprises. Regarding bets, under alignment, as in \citet{Sebenius_Geanakoplos_1983}, no zero-sum bet can give every agent a strict expected gain at every real state, since that gain would then be common knowledge. Under misalignment, their conclusion survives whenever each agent is certain that the agents' joint willingness to bet is common belief, whereas a bet from which every agent expects to gain strictly at every real state, with each agent certain that her own strict expected gain is common belief, exists exactly when the state core is empty.

%%%%%%%%%%%%%%%%%%%%%%%%%%%%%%%%%%%%%%
%%%%%%%%%%%%%%%%%%%%%%%%%%%%%%%%%%%%%%
%%%%%%%%%%%%%%%%%%%%%%%%%%%%%%%%%%%%%%
%%%%%%%%% SUB-Section %%%%%%%%%%%%%%%%
%%%%%%%%%%%%%%%%%%%%%%%%%%%%%%%%%%%%%%
%%%%%%%%%%%%%%%%%%%%%%%%%%%%%%%%%%%%%%
%%%%%%%%%%%%%%%%%%%%%%%%%%%%%%%%%%%%%%
\subsection{Related Literature}
\label{subsec:related_literature}

This work belongs to the literature stemming from \citet{Aumann_1976}, where agents do not have to know one another's realized information, but it suffices that their posterior probabilities be common knowledge. The literature on dialogues asks what happens if the agents initially disagree and communicate their probabilities to one another. In the case of a bet, it is the agents' willingness to accept the bet that conveys information.

\citet{Bacharach_1979} studied dialogues in a \say{standard} Bayesian model. With finite information partitions, \citet{Geanakoplos_Polemarchakis_1982} show that exchanging posteriors leads to agreement after finitely many rounds when each nonempty cell of the join of the partitions has positive prior probability. Their positivity condition ensures that the history generated at the realized state has positive probability, so that no agent is ever surprised. Under misalignment, the realized state can be a null event and this guarantee is lost. Regularity plays the role of their condition: at a regular state no agent is surprised and the dialogue terminates in agreement as in \Mref{prop:agreement}. Without regularity, \Mref{thm:surprises} shows that persistent disagreement requires that every agent be surprised eventually.  What the agents communicate and who hears each report also matter: \citet{Cave_1983} studies the communication of decisions that satisfy a consistency condition under unions of information cells, \citet{Nielsen_1984} considers the convergence of conditional expectations, \citet{McKelvey_Page_1986} show when common knowledge of an aggregate statistic suffices for agreement, and \citet{Parikh_Krasucki_1990} study protocols in which pairs of agents communicate in turn. More recently, \citet[Proposition~2(i)]{Di_Tillio_et_al_2022} show that any pair of sequences of reports strictly between $0$ and $1$ can arise under a common prior once they drop a positivity condition on limiting information. As in our model, everyone announces the probability of the same event simultaneously, but their agents can condition at every finite stage of the dialogue. In our finite model, an agent may rule out a history she observes after finitely many rounds, as in Paris, where each agent rules out the very first pair of reports. We ask when such a history is inevitable and which conclusions about agreement are independent of what the agents report thereafter.

\citet{Sebenius_Geanakoplos_1983} ask what agents can infer from one another's willingness to accept a bet. In the exchange economy of \citet{Milgrom_Stokey_1982}, agents start from an ex ante Pareto-efficient allocation, receive private information and have the opportunity to trade. Common knowledge that a trade is acceptable to everyone rules out a strict improvement under their assumptions.\footnote{The hypotheses needed to preclude speculative trade depend on the trading environment. \citet{Gizatulina_Hellman_2019} give conditions under which no trade follows even with heterogeneous priors.} Our analysis concerns the agents' willingness to accept a given bet. The distinction matters in Paris, where each agent expects the other to refuse.

One reason agents may reason on different state spaces is that they are aware of different contingencies \citep{Heifetz_et_al_2006,Schipper_2015}. \citet{Heifetz_et_al_2013b} rule out common certainty of strict preference for speculative trade under their positive common prior assumption. \citet{Galanis_2018} shows how differential awareness can nevertheless make speculation possible. In Paris, both forecasters can describe the same weather and understand what a probability of rain means. They attach the same meaning to each announcement, whereas \citet{Halpern_Kets_2015} allow the same words to describe different events for different agents. Ann understands Bob's announcement perfectly well. Before she heard it, she had ruled out his having any belief that would lead him to make it.

Another approach asks what becomes of agreement when beliefs about one's information can be mistaken. \citet{Bonanno_Nehring_1998,Bonanno_Nehring_1999} study truth and common priors in models of interactive beliefs. \citet{Hellman_2013b} drops the truth axiom and studies agreement in models of interactive KD45 belief. His delusional priors may give positive probability to states at which an agent is deluded, and such a prior need not rule out common belief of disagreement. Under a condition, namely, weak common belief in truth, a common delusional prior exists if and only if no bet is commonly believed to be strictly profitable for everyone. Our common prior gives probability $0$ to every real state outside the agents' views, and no agent is deluded within them. Thus, his condition holds at every real state, in line with \Mref{cor:no_bet}. What our model adds is the weaker hypothesis that each agent is certain that her \emph{own} assessment is common belief, under which the agents can disagree and bet, as in Paris. \citet{Geanakoplos_2021} studies speculation and consensus when information need not be partitional. \citet{Lederman_2015} asks which features of the prior and the updating rule the agents must commonly know for the agreement argument. In our model, each view carries ordinary information partitions. An agent can be certain that her forecast is common belief even though another agent expects her to give a different forecast. In Paris, Bob expects Ann to report $0$.

Finally, this paper belongs to a series of three papers where we introduce and study misalignment. In particular, we use the framework for misaligned hierarchies of beliefs of \citet{Guarino_Ziegler_2026a} to construct each agent's view, whereas in the companion paper \cite{Guarino_Ziegler_2026b} we use these views to study strategic reasoning.\footnote{In the terminology employed in these papers, \Say{agent-dependent type structures}. \cite{Guarino_Ziegler_2026a} and \cite{Guarino_Ziegler_2026b} are updated versions of \cite{Guarino_Ziegler_2025} and \cite{Guarino_Ziegler_2022}, respectively. All these papers share the same core notions, which are also those employed in the present work.} The Paris example already appears in \citet[Example 1]{Guarino_Ziegler_2025}. Section 6 of that version uses a family of view-specific priors together with a positive measure on the real states that preserves relative likelihoods on the relevant overlaps. Here, one measure reproduces the beliefs of all the real types and all the types reached by following their beliefs. The set of real states can have probability $0$ under that measure.

%%%%%%%%%%%%%%%%%%%%%%%%%%%%%%%%%%%%%%
%%%%%%%%%%%%%%%%%%%%%%%%%%%%%%%%%%%%%%
%%%%%%%%%%%%%%%%%%%%%%%%%%%%%%%%%%%%%%
%%%%%%%%% SUB-Section %%%%%%%%%%%%%%%%
%%%%%%%%%%%%%%%%%%%%%%%%%%%%%%%%%%%%%%
%%%%%%%%%%%%%%%%%%%%%%%%%%%%%%%%%%%%%%
%%%%%%%%%%%%%%%%%%%%%%%%%%%%%%%%%%%%%%
\subsection{Synopsis}
\label{subsec:synopsis}

The remainder of the paper is organized as follows, with the understanding that, even if throughout this work we constantly employ scenarios---such as the recurring Paris example---with two agents, namely, Ann and Bob, definitions and results apply to an arbitrary finite set of agents, unless stated otherwise. Thus, in \Sref{sec:interactive_epistemology_under_misalignment}, we introduce the tools of our analysis, namely: types and real types as primitives employed to define misalignment; the view of each agent, i.e., her agent-dependent state space, along with the naive closure of the real states and the knowledge-belief structures they induce; an appropriate notion of common prior under misalignment, defined on the naive closure. In \Sref{sec:static}, we address agreement before communication: we introduce belief operators along with common belief, we characterize when the agents agree on every event for which each is certain that her own assessment is common belief, and we introduce the state core and regularity. \Sref{sec:dialogues_under_misalignment} is devoted to dialogues, where we establish when agreement follows independently of how the agents respond to a surprise, what initial disagreement implies with two agents, and what the agents learn from the announcements. In \Sref{sec:bets}, we turn to bets, distinguishing certainty of joint acceptance being common belief from certainty of one's own strict gain being common belief. In \Sref{sec:discussion}, we relate agreement and regularity to the profile of views, and we address the extension beyond finite spaces. Finally, \Sref{sec:taxonomy_examples} collects examples of regularity and agreement for different profiles of views.

%%%%%%%%%%%%%%%%%%%%%%%%%%%%%%%%%%%%%%
%%%%%%%%%%%%%%%%%%%%%%%%%%%%%%%%%%%%%%
%%%%%%%%%%%%%%%%%%%%%%%%%%%%%%%%%%%%%%
%%%%%%%%%%%%%%%%%%%%%%%%%%%%%%%%%%%%%%
%%%%%%%%%%%%%%%%%%%%%%%%%%%%%%%%%%%%%%
%%%%%%%% SECTION %%%%%%%%%%%%%%%%%%%%%
%%%%%%%%%%%%%%%%%%%%%%%%%%%%%%%%%%%%%%
%%%%%%%%%%%%%%%%%%%%%%%%%%%%%%%%%%%%%%
%%%%%%%%%%%%%%%%%%%%%%%%%%%%%%%%%%%%%%
%%%%%%%%%%%%%%%%%%%%%%%%%%%%%%%%%%%%%%
%%%%%%%%%%%%%%%%%%%%%%%%%%%%%%%%%%%%%%
\section{Beliefs and Agent-Dependent State Spaces}\label{sec:interactive_epistemology_under_misalignment}

%%%%%%%%%%%%%%%%%%%%%%%%%%%%%%%%%%%%%%
%%%%%%%%%%%%%%%%%%%%%%%%%%%%%%%%%%%%%%
%%%%%%%%%%%%%%%%%%%%%%%%%%%%%%%%%%%%%%
%%%%%%%%% SUB-Section %%%%%%%%%%%%%%%%
%%%%%%%%%%%%%%%%%%%%%%%%%%%%%%%%%%%%%%
%%%%%%%%%%%%%%%%%%%%%%%%%%%%%%%%%%%%%%
%%%%%%%%%%%%%%%%%%%%%%%%%%%%%%%%%%%%%%
\subsection{Real Types and the Beliefs They Generate}
\label{subsec:CHBs_types}

Ann's probability of rain is enough to predict her first report. Thus, to understand what that report will tell Bob, we also need his beliefs about the probabilities Ann might assign, with higher orders entering when Ann starts to ask what Bob expects to learn from her and vice versa.

We describe these beliefs for a finite set $\Agents$ of at least two agents and a finite nonempty set $\SNatures$ of states of Nature, endowed with the discrete topology.\footnote{We keep the notation $\SNatures$ for Nature from \citet{Guarino_Ziegler_2026a}, since in a game there may also be payoff-relevant characteristics of the players. Here, the primitive uncertainty is only about the event on which the agents forecast or bet.} For a compact metrizable space $\ArbSet$, we write $\Delta (\ArbSet)$ for the space of Borel probability measures endowed with the topology of weak convergence. Thus, a first-order belief specifies probabilities over states of Nature, so $\Hiers_i^1 \defined \Delta (\SNatures)$. At the second order, agent $i$ has a joint belief about Nature and the other agents' first-order beliefs. Its marginal on Nature must agree with her first-order belief. Thus,
\begin{equation*}
\Hiers_i^2 \defined \Set{(\mu_i^1, \mu_i^2) \in \Hiers_i^1 \times \Delta (\SNatures \times \Hiers_{-i}^1) | \operatorname{marg}_{\SNatures} \mu_i^2 = \mu_i^1}.
\end{equation*}
More generally, suppose the spaces have been defined through order $m \in \Naturals \defined \{1, 2, \dots\}$, with $\Naturals_0 \defined \Naturals \cup \{0\}$, and write $\hierfun_i^m \defined (\mu_i^1, \ldots, \mu_i^m)$ for a member of $\Hiers_i^m$, i.e., $\Hiers_i^m$ denotes the space of agent $i$'s coherent hierarchies through order $m$ with $\Hiers_{-i}^m \defined \prod_{j \in \Agents \setminus \{i\}} \Hiers_j^m$. At order $m + 1$, agent $i$ has a joint belief about Nature and the other agents' hierarchies through order $m$. Keeping the state of Nature and dropping the last order of each other agent's hierarchy must recover $\mu_i^m$. With the marginal understood as the pushforward under this projection (where, for $m = 1$, $\SNatures \times \Hiers_{-i}^{0}$ is understood as $\SNatures$), we obtain
\begin{equation*}
\Hiers_i^{m + 1} \defined \Set{(\hierfun_i^m, \mu_i^{m + 1}) \in \Hiers_i^m \times \Delta (\SNatures \times \Hiers_{-i}^m) | \operatorname{marg}_{\SNatures \times \Hiers_{-i}^{m - 1}} \mu_i^{m + 1} = \mu_i^m}.
\end{equation*}
Thus, in particular, a \emph{type} $\type_i = (\mu_i^1, \mu_i^2, \ldots)$ is an infinite hierarchy whose first $m$ orders belong to $\Hiers_i^m$ for every $m \in \Naturals$ with the \emph{universal type space} $\UTypes_i \defined \varprojlim_{\ell \in \Naturals} \Hiers_i^\ell$, which collects all the types of each agent, being compact metrizable.\footnote{The inverse limit consists of the sequences of finite hierarchies that agree under truncation, with the topology inherited from their product \citep[Section~2.5]{Engelking_1989}. For the weak topology on probability measures, see \citet[Chapter~15]{Aliprantis_Border_2006}.} Now, letting $\UTypes_{-i} \defined \prod_{j \neq i} \UTypes_j$, the hierarchy $\type_i$ determines a unique belief $\belhom_i (\type_i)$ on $\SNatures \times \UTypes_{-i}$ with marginal $\mu_i^1$ on Nature and marginal $\mu_i^{m + 1}$ on $\SNatures \times \Hiers_{-i}^m$ for every $m \in \Naturals$, where the map $\belhom_i : \UTypes_i \to \Delta (\SNatures \times \UTypes_{-i})$ is a homeomorphism as established in \cite{Mertens_Zamir_1985}. In our finite examples we specify each type's belief about Nature and the other agents' type labels. Iterating these beliefs gives the hierarchy associated with each label, as in the type representation of \citet{Harsanyi_1967-1968}.\footnote{Universality also has a characterization in terms of maps between type structures. \citet[Sections~3.4 and~5.2.3]{Guarino_2025} discusses the distinction and its extension to types with conditional beliefs.}

To compare Ann's and Bob's probabilities of rain, we need to evaluate their beliefs on the same event. Let $\UStates \defined \SNatures \times \prod_{j \in \Agents} \UTypes_j$. At $\state \defined (\snature, \type) \in \UStates$, write $\tau_i (\state) \defined \type_i$ and $\tau (\state) \defined \type$. The belief $\belhom_i (\type_i)$ specifies the probabilities that $i$ assigns to events concerning Nature and the other agents' types. Inserting $\type_i$ as $i$'s own coordinate gives a probability measure $\typehom{i}{\state}$ on $\UStates$. Thus, $\typehom{i}{\state}$ depends only on $\tau_i (\state)$ and assigns probability $1$ to $i$ having type $\type_i$.\footnote{Formally, $\typehom{i}{\state}$ is the pushforward of $\belhom_i (\type_i)$ under the map that inserts $\type_i$ in the $i$th coordinate of the type profile. Dropping that coordinate recovers $\belhom_i (\type_i)$.} Also, we use the usual notation for events defined by random variables, e.g., $\{\tau_i = \type_i\} \defined \Set{\state \in \UStates | \tau_i (\state) = \type_i}$ and $\{\tau = \type\} \defined \Set{\state \in \UStates | \tau (\state) = \type}$, and, when considering a smaller state space, we understand these events to be restricted to that space. In particular, fixing the types of Ann and Bob does not settle the weather.

For each agent $i \in \Agents$, let $\Types_i \subseteq \UTypes_i$ be the nonempty finite set of types that we---as analysts---admit for $i$ in the interaction under study, with its elements being her \emph{real types}. The set of \emph{real states} is $\States \defined \SNatures \times \prod_{j \in \Agents} \Types_j$. Thus, any profile of real types can occur with any state of Nature and we use the expression \Say{realized} for the particular state or type profile at which we evaluate the agents' beliefs. The set $\Types_j$ is a restriction in our description of the interaction: agent $i$'s belief about $j$ is already part of her type, and it can assign probability to types outside $\Types_j$.

\begin{definition}[Misaligned Type Space]
\label{def:misaligned_type_space}
The type space $\prod_{j \in \Agents} \Types_j$ is \emph{misaligned} if there are distinct agents $i, j \in \Agents$ and a type $\type_i \in \Types_i$ such that
\begin{equation*}
\marg_{\UTypes_j} \belhom_i (\type_i) \big(\UTypes_j \setminus \Types_j \big) > 0 .
\end{equation*}
\end{definition}

Equivalently, misalignment means $\typehom{i}{\state} (\States) < 1$ for some agent $i$ and some real state $\state$. We call the type space \emph{aligned} if every real type assigns probability $1$ to the other agents having real types. In Paris, Ann is certain that Bob assigns probability $1$ to rain, while the only type we admit for Bob assigns probability $0$ to rain. The discrepancy is already visible in Ann's second-order belief, i.e., her belief about Bob's forecast: if a type certain of rain were also real for Bob, Ann could make exactly the same mistake about his realized forecast. In that case her expectation that Bob is certain of rain would, by itself, be consistent with the types we admit for him.

Misalignment can also arise at a higher order. Suppose Ann assigns probability $\sfrac{1}{2}$ to rain. Every real type of Bob also assigns $\sfrac{1}{2}$ to rain and is certain that Ann will report $\sfrac{1}{2}$. Ann is certain that Bob will report $\sfrac{1}{2}$ and that he gives positive probability to her reporting $1$. Both forecasters correctly anticipate the other's forecast of $\sfrac{1}{2}$, with the mistake lying in what Ann thinks Bob believes about \emph{her} forecast. Every type we admit for him rules out her reporting $1$. It is therefore Ann's third-order belief that reveals the discrepancy.\footnote{The order at which we detect the discrepancy may depend on the set of real types. Admitting another type for Bob may eliminate a discrepancy at one order and leave one at a higher order.} More generally, when $\Types_j$ is finite, assigning positive probability to types outside $\Types_j$ entails assigning positive probability, at some finite order, to hierarchies through that order which no member of $\Types_j$ has.\footnote{See \citet[Section~3]{Guarino_Ziegler_2025}.} Indeed, the events that $j$'s hierarchy agrees with some real type through the first $m$ orders decrease to the event that her type is real. Finiteness of $\Types_j$ ensures that a hierarchy matching a real type at every finite order must match one and the same real type at all orders.

Suppose we want to follow Ann's reasoning when she assigns positive probability to a type of Bob outside $\Types_\Bob$: we must include both the states that Ann considers possible and the states that this type of Bob considers possible in turn. Now, write $\supp \mu$ for the support of a probability measure $\mu$, i.e., the smallest closed set to which it assigns probability $1$: on a finite space, its members are precisely the elements to which $\mu$ assigns positive probability. Thus, a nonempty set $\BCStates \subseteq \UStates$ is \emph{belief-closed} if $\supp \typehom{i}{\state} \subseteq \BCStates$ for every $\state \in \BCStates$ and every agent $i$. Within such a set we can follow any represented type's beliefs without leaving the set. In particular, $\States$ is belief-closed exactly when the real type space is aligned.

The starting point depends on whose reasoning we follow. For $\ArbSet \subseteq \UStates$ write $\Closure^i (\ArbSet) \defined \bigcup_{\state \in \ArbSet} \supp\typehom{i}{\state}$ for the states reached in one step by following $i$'s beliefs at $\ArbSet$. To obtain $i$'s view, we take the first step using only her real types, so $\widehat{\States}^{1}_i \defined \Closure^i (\States)$. From then on we follow the beliefs of every agent at every state reached. This gives
\begin{equation*}
\widehat \States_i^{m + 1} \defined \widehat{\States}^{m}_i \cup \bigcup_{j \in \Agents} \Closure^j (\widehat{\States}^{m}_i)
 \qquad \text{and} \qquad
 \ADStates^i \defined \ac_i (\States) \defined \overline{\bigcup_{\ell \in \Naturals} \widehat{\States}^{\ell}_i}.
\end{equation*}
We call $\ADStates^i$ agent $i$'s \emph{view} or her \emph{agent-dependent state space}, which includes the possibilities entertained by all real types of the agent under consideration, and we assume throughout that each view is finite: under this assumption the increasing sequence stabilizes, so that taking its topological closure adds no states.\footnote{For the related notion of a belief subspace, see \citet[Definition~2.15]{Mertens_Zamir_1985} and \citet[Chapter~III, Section~1.b(5)]{Mertens_et_al_2015}. Here the starting set depends on whose beliefs we follow.} 

Now, we also need a space on which we can describe the actual situation, even when each participant had ruled it out. Thus, given a nonempty $\ArbSet \subseteq \UStates$, we let $\Naive (\ArbSet)$ be the intersection of the belief-closed sets containing $\ArbSet$, where this intersection contains $\ArbSet$ and is itself belief-closed. We call $\Naive (\States)$ the \emph{naive closure} of the real states.\footnote{The union of the views alone might not contain the real states. Conversely, starting from the real states alone does not necessarily allow us to describe what the agents believe about one another.}

\begin{lemma}
\label{lem:minimality}
Given an agent $i \in \Agents$,
\begin{enumerate}[leftmargin=*,label=\arabic*)]
\item the set $\ADStates^i$ is the smallest belief-closed set containing the supports of $i$'s real types;

\item the naive closure $\Naive (\States)$, i.e., the smallest belief-closed set containing $\States$, is
\begin{equation}
\label{eq:naive_union}
\Naive (\States) = \States \cup \bigcup_{j \in \Agents} \ADStates^j .
\end{equation}
\end{enumerate}
\end{lemma}

\begin{proof}
We establish the points in the order in which they are presented in the statement of the result.
\begin{enumerate}[leftmargin=*,label=\arabic*)]
\item Any belief-closed set containing $\widehat \States_i^1$ contains each successive $\widehat \States_i^m$, hence $\ADStates^i$. At stabilization, $\ADStates^i$ itself contains all the supports generated by its members, i.e., it is belief-closed.

\item On the right of \Mref{eq:naive_union}, a state in $\States$ has its $j$-belief supported in $\ADStates^j$, and a state in any $\ADStates^j$ has every agent's belief supported there. The union is therefore belief-closed and contains $\States$. Conversely, every belief-closed superset of $\States$ contains each $\widehat \States_j^1$ and hence, by the first point, each $\ADStates^j$. \qedhere
\end{enumerate}
\end{proof}

A type represented in a view but outside the set of real types for the agent under consideration is an \emph{imaginary type}. To say what Ann attributes to such a type of Bob, we need both the probabilities Bob assigns to events and the distinctions his information allows him to make. We can obtain both from the types once we specify the states in the view.

Given a finite belief-closed $\BCStates \subseteq \UStates$, before any reports are made, each agent observes her own type. Write $\Partition_i (\BCStates)$ for the partition of $\BCStates$ by $i$'s type. At $\state \defined (\snature, \type) \in \BCStates$, the cell containing $\state$ is $\Set{\state' \in \BCStates | \tau_i (\state') = \type_i}$. Since $\BCStates$ is belief-closed, $\typehom{i}{\state} (\BCStates) = 1$. Hence, we can regard $\typehom{i}{\state}$ as a probability measure on $\BCStates$ by restricting it to subsets of $\BCStates$. We denote the resulting map from $\BCStates$ to $\Delta (\BCStates)$ by $P_{i, \BCStates}$. With $\statefun_{\BCStates} (\snature, \type) = \snature$, the induced \emph{knowledge-belief structure} is
\begin{equation*}
\bigl(\BCStates, 2^{\BCStates}, \statefun_{\BCStates}, (\Partition_j (\BCStates), P_{j, \BCStates})_{j \in \Agents} \bigr).
\end{equation*}

At $\state \defined (\snature, \type) \in \BCStates$, agent $i$ \emph{knows} an event $F \subseteq \BCStates$ if $\Set{\state' \in \BCStates | \tau_i (\state') = \type_i} \subseteq F$, and she is \emph{certain} of $F$ if $\typehom{i}{\state} (F) = 1$. Now, an event an agent knows is true at $\state$ because her cell contains $\state$ and it also has probability $1$ because her belief is concentrated on her own type. Moreover, her belief is constant on her cell, so she knows the probability she assigns to each event.\footnote{See \citet[Section~12]{Aumann_1999b} for the partitional formulation. For the role of the event space in questions of universality, see \citet{Heifetz_Samet_1998b} and \citet{Meier_2005,Meier_2008}.} When $\BCStates = \ADStates^i$, $\Partition_j (\BCStates)$ describes the information that $i$ attributes to $j$, and $\typehom{j}{\state}$ gives the belief she attributes to $j$ at $\state$. 

\begin{example}[label=ex:misalignment,name=The Paris Example]
Let $\SNatures \defined \{\rain, \sun\}$, where $\rain$ denotes rain in Paris tomorrow and $\sun$ denotes no rain. Write $a_\rain, a_\sun$ for Ann's two types and $b_\rain, b_\sun$ for Bob's: a subscript $\rain$ means certainty of rain at every order and a subscript $\sun$ means certainty of no rain at every order. Thus, at $\state_\rain \defined (\rain, a_\rain, b_\rain)$ both agents assign probability $1$ to $\state_\rain$, and at $\state_\sun \defined (\sun, a_\sun, b_\sun)$ both assign probability $1$ to $\state_\sun$. Each type has the same belief wherever it occurs. We let $\Types_\Ann \defined \{a_\rain\}$ and $\Types_\Bob \defined \{b_\sun\}$, so $\States = \SNatures \times \{a_\rain\} \times \{b_\sun\}$. Ann at her real type assigns probability $1$ to $\state_\rain$, and every type there assigns probability $1$ to that same state. Hence, $\ADStates^\Ann = \{\state_\rain\}$. The same reasoning gives $\ADStates^\Bob = \{\state_\sun\}$. The naive closure contains four states, the two real states and the two states the agents consider possible.
\end{example}

In Ann's view the rain state $\state_\rain$ is the only state in her information cell. She therefore knows that it rains at $\state_\rain$ within that view. On the full naive closure, her type also occurs at $(\sun, a_\rain, b_\sun)$. There she has exactly the same probability-$1$ belief in rain, but the larger information cell leaves the weather open. The choice of the smallest belief-closed view matters for what Ann's type establishes on that space. As we show in \Mref{lem:invariance}, her type gives the same report on both spaces after any fixed history.\footnote{For instance, on the full closure Ann knows that Bob is certain of the weather. However, she might not know of which weather outcome he is certain.}

The analyst can describe the realized pair $(a_\rain, b_\sun)$ in either weather. At each of these two real states, Ann expects Bob to have type $b_\rain$ and Bob expects Ann to have type $a_\sun$. To evaluate what they believe at these states we can use their types directly, even though neither view contains the realized pair.

%%%%%%%%%%%%%%%%%%%%%%%%%%%%%%%%%%%%%%
%%%%%%%%%%%%%%%%%%%%%%%%%%%%%%%%%%%%%%
%%%%%%%%%%%%%%%%%%%%%%%%%%%%%%%%%%%%%%
%%%%%%%%% SUB-Section %%%%%%%%%%%%%%%%
%%%%%%%%%%%%%%%%%%%%%%%%%%%%%%%%%%%%%%
%%%%%%%%%%%%%%%%%%%%%%%%%%%%%%%%%%%%%%
%%%%%%%%%%%%%%%%%%%%%%%%%%%%%%%%%%%%%%
\subsection{A Common Prior on the Naive Closure}
\label{subsec:standing_assumption_naive}

Can a single probability measure reproduce what both forecasters believe before they communicate? Conditioning it on Ann's type should give her belief about Bob and the weather, whereas conditioning it on a type she attributes to Bob should also give the belief she attributes to him. On a finite belief-closed $\BCStates$, a \emph{common prior} is a probability measure whose conditional on every type cell of positive probability agrees with the belief of its type.\footnote{See \cite{Samet_1998} and \cite{Feinberg_2000}.} Also, a common prior is \emph{positive} if it assigns positive probability to every individual type cell in $\BCStates$.\footnote{\citet[Definitions~22 \&~25]{Hellman_Pinter_2024} distinguish positivity on every common-certainty component from the stronger requirement of positivity on every individual type cell, where we use the latter. In \citet{Heifetz_et_al_2013b} a common prior is a projective family of measures, one on each awareness space, each of which averages every agent's beliefs on that space over the events of which she is aware. Here, the prior is defined on a single space containing every represented type.}

\begin{definition}[Common Prior under Misalignment]
\label{def:common_prior_misalignment}
The real state space $\States$ \emph{admits a common prior under misalignment} if $\Naive (\States)$ admits a positive common prior $\cprior$.
\end{definition}

Thus, a real state space admits a common prior under misalignment if for every agent $i$ and every $\state \defined (\snature, \type) \in \Naive (\States)$, we have $\cprior (\tau_i = \type_i) > 0$ and
\begin{equation}
\label{eq:prior_factorization}
\typehom{i}{\state} (F) = \cprior \Rounds{ F | \tau_i = \type_i }
\end{equation}
for every  $F \subseteq \Naive (\States)$. Now, when the real type space is aligned, $\Naive (\States) = \States$ and \Mref{def:common_prior_misalignment} gives the usual common prior with positive probability on each individual type cell. With misalignment, the same condition also applies to the beliefs attributed to imaginary types. 

\begin{example}[continues=ex:misalignment,name=Common Prior under Misalignment]
In Paris, a common prior must reproduce the beliefs of $a_\rain$ and $b_\sun$, the types that Ann and Bob actually hold. It must also reproduce the beliefs of $b_\rain$, the type Ann attributes to Bob, and $a_\sun$, the type Bob attributes to Ann. Every such prior has the form $\alpha \delta_{\state_\rain} + (1 - \alpha) \delta_{\state_\sun}$ for $0 < \alpha < 1$, where $\delta_\state$ assigns probability $1$ to $\state$. Conditioning on $a_\rain$ or $b_\rain$ gives probability $1$ to $\state_\rain$. Conditioning on $a_\sun$ or $b_\sun$ gives probability $1$ to $\state_\sun$. Each individual type has positive probability, yet the pair $(a_\rain, b_\sun)$ has probability $0$. The four interim beliefs leave $\alpha$ undetermined.
\end{example}

Positivity matters for real and imaginary types alike. Setting $\alpha = 1$ in Paris would leave conditioning silent about both dry-weather types, including Bob's real type $b_\sun$. We interpret the common prior as a consistency condition on interim beliefs. If we also wanted to describe how often a given pair of real types occurs, we would need to specify a distribution on real type profiles. The model supplies the admissible profiles and imposes no such distribution.\footnote{The distinction between an \emph{ex ante} interpretation of a prior and a restriction on \emph{interim} beliefs also figures in the exchange between \citet{Gul_1998} and \citet{Aumann_1998b}.} Below, a common prior on the naive closure means a prior satisfying \Mref{def:common_prior_misalignment}.

We can check this condition either on the naive closure or in each agent's view. The first step is to see what happens to a common prior when we restrict it to a smaller space on which all the represented beliefs can still be evaluated.
\begin{lemma}\label{lem:restriction}
Given a finite belief-closed $\BCStates$ and a positive common prior $q$ on $\BCStates$, each nonempty belief-closed $D \subseteq \BCStates$ has $q (D) > 0$, and $q \Rounds{\cdot | D}$ is a positive common prior on $D$.
\end{lemma}

\begin{proof}
If an $i$-cell $c$ of $\BCStates$ meets $D$, the belief of the type on $c$ is concentrated on $D$. Hence, $q (c \cap D) = q (c) > 0$. Since $D$ meets at least one such cell, $q (D) > 0$. For any $F \subseteq D$, conditioning $q \Rounds{\cdot | D}$ on $c \cap D$ gives $q (F \cap c)/q (c)$, the probability of $F$ assigned by this type.\footnote{For instance, restricting the closure in Paris to Ann's view removes the two real states from her type cell. The probability of that cell remains unchanged.}
\end{proof}

\begin{proposition}\label{prop:localglobal}
Given the real state space $\States$, a positive common prior exists on $\Naive (\States)$ if and only if each view $\ADStates^i$ admits a positive common prior for the beliefs of all agents on that view.
\end{proposition}

\begin{proof}
$[\Rightarrow]$ Suppose that $\Naive (\States)$ admits a positive common prior. Restriction to $\ADStates^i$ proves the claim by \Mref{lem:restriction}.

%%%

\noindent $[\Leftarrow]$ Suppose that each view admits a positive common prior. Choose a positive common prior $q^i$ on each $\ADStates^i$ and extend it by zero to $\Naive (\States)$. Let an agent $j$ and a type cell $c$ of $j$ on $\Naive (\States)$ be arbitrary, and let $\mu$ be the belief of its type. If $c$ meets $\ADStates^i$, belief-closedness gives $\mu (\ADStates^i) = 1$. Conditioning $q^i$ on the local cell $c \cap \ADStates^i$ therefore gives $\mu$ on the whole closure. It follows that $q^i (F \cap c) = q^i (c) \mu (F)$ for every event $F$. This identity also holds if $c$ misses $\ADStates^i$, since both sides vanish. By \Mref{eq:naive_union}, imaginary types occur only in the views. Each real type occurs in its own view because it assigns probability $1$ to itself. Consequently, the equally weighted mixture of the $q^i$ gives every cell positive mass. Summing the above identities with these weights and dividing by the probability of the cell gives \Mref{eq:prior_factorization}.
\end{proof}

The proposition explains why consistency within each view is enough. On any type cell that two views share, their priors must reproduce the same conditional belief. The relative weights of entire components can nevertheless be undetermined, as the free parameter $\alpha$ in Paris illustrates.\footnote{We could have used any strictly positive weights summing to $1$. If the views overlap, the weight given to $q^i$ does not have to be equal to the prior probability of $\ADStates^i$.}

Now, it is worth showing, as we do next, what would go wrong if the prior had to reproduce only the beliefs of the real types.

\begin{example}[label=ex:positivity,name=Beliefs Attributed to Imaginary Types]
Let Nature have two rain states $\rain_1, \rain_2$ and one dry state $\sun$, and suppose that Ann and Bob have respective real types $a, b$. Write $\state^1 \defined (\rain_1, a, b)$, $\state^2 \defined (\sun, a', b)$ and $\state^3 \defined (\rain_2, a', b)$, where $a'$ is an imaginary type of Ann. Ann at $a$ assigns probability $1$ to $\state^1$ and Ann at $a'$ assigns probability $1$ to $\state^3$. Bob at $b$ has belief $\nu \defined \sfrac{1}{2} \, (\delta_{\state^1} + \delta_{\state^2})$. Conditioning $\nu$ on $a$ or $b$ gives exactly the corresponding real type's belief. Both real types give positive probability to $\state^1$. To reproduce $b$'s belief a positive common prior would have to give $\state^2$ positive mass. To reproduce the imaginary type $a'$ it would have to give $\state^2$ zero mass. Both types of Ann assign rain probability $1$ and Bob gives it probability $\sfrac{1}{2}$. These are the forecasts at every state in either view. Each forecaster therefore expects the pair $(1, \sfrac{1}{2})$ and expects everyone to expect it at every order. Hearing it eliminates no state in either view. The reports remain different however often the question is repeated, even though each real type assigned positive probability to the realized pair. Agreement fails because the proposed prior does not reproduce the belief Bob attributes to Ann. The two rain states allow $a$ and $a'$ to have different beliefs about Nature even though their rain forecasts agree.\footnote{If $\rain_1$ and $\rain_2$ were identified, the two types of Ann in this example would have identical hierarchies. They agree on the weather and both are certain of Bob's type.}
\end{example}

It will be useful to know which states a common prior can give positive probability. Thus, let $U \defined \bigcup_{j \in \Agents} \ADStates^j$ and observe that, under our finiteness assumptions, $U$ is precisely the support of every positive common prior on $\Naive (\States)$: indeed, each state in a view received positive probability from some represented type in the construction. By \Mref{eq:prior_factorization}, that type's cell has positive prior mass and so does the state. Conversely, a state outside $U$ is real by \Mref{eq:naive_union}. Positive prior mass there would place it in the support of each of its real types and hence in their views. Every type in the closure occurs in $U$, so any positive common prior on $U$ also extends by zero to the full closure. Keeping the real states in the domain lets us evaluate the agents' beliefs even at real states to which the prior assigns probability $0$.

%%%%%%%%%%%%%%%%%%%%%%%%%%%%%%%%%%%%%%
%%%%%%%%%%%%%%%%%%%%%%%%%%%%%%%%%%%%%%
%%%%%%%%%%%%%%%%%%%%%%%%%%%%%%%%%%%%%%
%%%%%%%%%%%%%%%%%%%%%%%%%%%%%%%%%%%%%%
%%%%%%%%%%%%%%%%%%%%%%%%%%%%%%%%%%%%%%
%%%%%%%% SECTION %%%%%%%%%%%%%%%%%%%%%
%%%%%%%%%%%%%%%%%%%%%%%%%%%%%%%%%%%%%%
%%%%%%%%%%%%%%%%%%%%%%%%%%%%%%%%%%%%%%
%%%%%%%%%%%%%%%%%%%%%%%%%%%%%%%%%%%%%%
%%%%%%%%%%%%%%%%%%%%%%%%%%%%%%%%%%%%%%
%%%%%%%%%%%%%%%%%%%%%%%%%%%%%%%%%%%%%%
\section{Agreement before Communication}
\label{sec:static}

Before anyone speaks, Ann can be right about her own forecast and wrong about what Bob expects her to say. We first ask when the agents' beliefs about their respective forecasts already imply agreement, to then look for a condition on the realized types that guarantees it.

%%%%%%%%%%%%%%%%%%%%%%%%%%%%%%%%%%%%%%
%%%%%%%%%%%%%%%%%%%%%%%%%%%%%%%%%%%%%%
%%%%%%%%%%%%%%%%%%%%%%%%%%%%%%%%%%%%%%
%%%%%%%%% SUB-Section %%%%%%%%%%%%%%%%
%%%%%%%%%%%%%%%%%%%%%%%%%%%%%%%%%%%%%%
%%%%%%%%%%%%%%%%%%%%%%%%%%%%%%%%%%%%%%
%%%%%%%%%%%%%%%%%%%%%%%%%%%%%%%%%%%%%%
\subsection{Higher-Order Beliefs about Forecasts}
\label{subsec:modal_operators}

Suppose Ann assigns rain probability $p$ and that she is certain that everyone expects her to report $p$, that everyone expects everyone to expect this report, and so on. The fact about which Ann reasons is that \emph{she assigns rain probability $p$}. Bob could anticipate her report exactly and give a different forecast himself. In Paris, Ann goes further and expects Bob to share her assessment of $1$.

To state the hypothesis we use the whole naive closure, so that the agents' beliefs can be evaluated at every real state. For an event $F \subseteq \Naive (\States)$, let
\begin{equation*}
\Bel_i (F) \defined \Set{\state \in \Naive (\States) | \typehom{i}{\state} (F) = 1}.
\end{equation*}
Thus, $\Bel_i (F)$ is the event that $i$ is certain of $F$. Write $\Bel_\Agents (F) \defined \bigcap_{j \in \Agents} \Bel_j (F)$ for the event that everyone is certain of $F$. At $\Bel_\Agents^2 (F) \defined \Bel_\Agents (\Bel_\Agents (F))$ everyone is certain that everyone is certain of $F$. Iterating, we obtain the event of \emph{common belief} in $F$, $\CB (F) \defined \bigcap_{n \geq 1} \Bel_\Agents^n (F)$. In particular, $F$ can be common belief at a state at which it is false. We write $\Bel_i \CB (F)$ for $\Bel_i (\CB (F))$.

Fix $E \subseteq \UStates$ and let $p_i (\state) \defined \typehom{i}{\state} (E)$. For $p \in [0, 1]$, the event that $i$ assigns probability $p$ to $E$ is $\{p_i = p\} \defined \Set{\state \in \Naive (\States) | p_i (\state) = p}$. At a real state $\realizedstate \defined (\snature, \type)$, our hypothesis for agent $i$ is
\begin{equation}
\label{eq:forecast_belief}
\realizedstate \in \Bel_i \CB\{p_i = p_i (\realizedstate)\}.
\end{equation}
In words, $i$ is certain that the probability she assigns to $E$ is common belief among the agents. Asking every participant to satisfy \Mref{eq:forecast_belief} makes a separate requirement about each agent's own forecast. Common belief of the whole profile of actual forecasts would require $\realizedstate \in \CB \bigl(\bigcap_{j \in \Agents}\{p_j = p_j (\realizedstate)\} \bigr)$. In Paris, neither agent expects the pair $(1, 0)$ that they are about to announce.\footnote{In the simple model of \citet[pp.~707--708]{Stalnaker_2002}, a speaker likewise presupposes what she believes to be common belief among the participants. \citet[p.~273]{Stalnaker_1975} used the expression \Say{presumed common knowledge} for what a speaker takes for granted in conversation. In \citet{Guarino_Ziegler_2026b} we use a related construction for conditional belief.} Ann's certainty about what Bob expects is a property of her type and can be evaluated before either agent has spoken.

To interpret this condition inside a view, fix a finite belief-closed $\BCStates$. Two states are in the same \emph{common-knowledge cell}, or \emph{meet cell}, if one can get from one to the other in finitely many steps, keeping some agent's type fixed at each step. An event is common knowledge at $\state$ within $\BCStates$ exactly when it contains this cell of $\state$.\footnote{This is the usual partitional definition as in \cite{Aumann_1976}. See also \cite{Battigalli_Bonanno_1999}.} The cell contains $\state$ itself and is a union of type cells for every agent. It is therefore belief-closed.

Which states in $\ADStates^i$ are consistent with $i$ having the type she actually has? For $\type_i \in \Types_i$, let $c_i (\type_i) \defined \Set{\state \in \ADStates^i | \tau_i (\state) = \type_i}$. This information cell contains the support of $i$'s belief at $\realizedstate$ and is therefore nonempty even when $\realizedstate \notin \ADStates^i$. Writing $M_i (\type_i)$ for the meet cell of $\ADStates^i$ containing $c_i (\type_i)$, we have
\begin{equation*}
c_i (\type_i) \subseteq M_i (\type_i) \subseteq \ADStates^i
 \qquad\text{and}\qquad
 \ADStates^i = \bigcup_{s_i \in \Types_i}M_i (s_i).
\end{equation*}
Indeed, the union on the right is belief-closed and contains the supports of all of $i$'s real types and it contains $\ADStates^i$ by \Mref{lem:minimality}, where the reverse inclusion follows from the definition of the cells.\footnote{Two different real types can occur in the same meet cell. Thus, the union might not have as many distinct cells as there are real types.}

\begin{proposition}\label{prop:belief_cell}
Given a positive common prior on $\Naive (\States)$, a real state $\realizedstate \defined (\snature, \type)$, an agent $i$ and an event $F \subseteq \Naive (\States)$, we have $\realizedstate \in \Bel_i \CB (F)$ if and only if $M_i (\type_i) \subseteq F$.
\end{proposition}

\begin{proof}
To prove the equivalence, observe that on a finite $\BCStates$, agent $j$ knows every event of which she is certain at $\state$ precisely when the support of her belief is her entire information cell in $\BCStates$. If the support is smaller, she is certain of that support even though her cell contains a state outside it. Under the positive common prior, every state in $U = \bigcup_j \ADStates^j$ has positive mass. By \Mref{eq:prior_factorization}, the support of a type consists of all states in $U$ with that type. If the type occurs in $\ADStates^i$, belief-closedness places its whole support there. Thus, the support of each represented type's belief is precisely its local type cell. In particular, $i$'s belief at $\realizedstate$ has support $c_i (\type_i)$. From any state in this cell, one step of positive probability for agent $j$ reaches exactly the states in $j$'s local type cell, including the starting state. The states reachable in one or more such steps constitute the meet cell $M_i (\type_i)$. The definition of $\CB (F)$ tests $F$ at every state reached in this way. Requiring $i$ to be certain of $\CB (F)$ therefore gives the equivalence.\footnote{Without a positive common prior the cell test can fail. In Case (iii) of \Sref{tab:noprior}, consider Bob at $b_1$ and let $F$ be the event that he has type $b_1$. Both types of Ann are certain of $F$, and following beliefs from $b_1$ stays in $F$ at every order. Bob's view also contains $(\rain, a_1, b_2)$, to which his other real type $b_2$ assigns probability $1$. This state shares Ann's type with $(\sun, a_1, b_1)$ in $b_1$'s support and so belongs to the meet cell of $b_1$.}
\end{proof}

The two sides of the equivalence in \Mref{prop:belief_cell} concern different questions. At the actual state $\realizedstate$, is agent $i$ certain that $F$ is common belief among the agents? Within $\ADStates^i$, is $F$ common knowledge at every state at which $i$ has her realized type? A positive common prior gives the two questions the same answer, even though $\realizedstate$ itself need not belong to $\ADStates^i$. Thus, the equivalence does not identify common belief with common knowledge.\footnote{What is subjective here is the choice of the state space. By \Mref{prop:belief_cell}, $M_i (\type_i)$ consists precisely of the states compatible with what agent $i$ presupposes at $\realizedstate$, in the sense of the simple model of \citet[p.~707]{Stalnaker_2002}. As Stalnaker observes, the presuppositions of different participants may differ from one another and from what is actually common belief among them. Knowledge remains factive \emph{within each view}. If an event is common knowledge at a state within an agent's view, it is true at that state.} In the Paris example, it is common knowledge within Ann's view that she assigns probability $1$ to rain and, at the actual state, Ann is certain that this is common belief, even if this is not actually Bob's belief, since he is certain that Ann assigns probability $0$ to rain.

Recall the argument underlying the agreement theorem of \citet{Aumann_1976}: since the agents' posterior probabilities are common knowledge at $\realizedstate$, both are constant on the meet cell containing $\realizedstate$ and, averaging over this cell, each agent's posterior probability must equal the prior probability of the event conditional on that same cell. What remains of this argument if each agent is certain that her \emph{own} posterior probability is common belief? From \Mref{prop:belief_cell}, agent $i$'s posterior probability is then constant on $M_i (\type_i)$ and agent $j$'s on $M_j (\type_j)$. These cells may differ, and neither need contain $\realizedstate$.

\begin{theorem}\label{thm:static}
Given a common prior under misalignment, a real state $\realizedstate \defined (\snature, \type)$ and two distinct agents $i, j \in \Agents$:
\begin{enumerate}[leftmargin=*,label=\arabic*)]
\item if $M_i (\type_i) \cap M_j (\type_j) \neq \emptyset$, then $p_i (\realizedstate) = p_j (\realizedstate)$ for every event $E \subseteq \Naive (\States)$ such that $\realizedstate \in \Bel_k \CB\{p_k = p_k (\realizedstate)\}$ for every $k \in \{i, j\}$;

\item if $M_i (\type_i) \cap M_j (\type_j) = \emptyset$, then there exists an event $E \subseteq \Naive (\States)$ such that $\realizedstate \in \Bel_k \CB\{p_k = p_k (\realizedstate)\}$ for every $k \in \{i, j\}$, $p_i (\realizedstate) = 1$, and $p_j (\realizedstate) = 0$.
\end{enumerate}
\end{theorem}

\begin{proof}
We establish the points in the order in which they are presented in the statement of the result.
\begin{enumerate}[leftmargin=*,label=\arabic*)]
\item Let an event $E$ with the stated property be arbitrary, and put $Z \defined M_i (\type_i) \cap M_j (\type_j)$. Since $Z$ is nonempty, it is belief-closed. Hence, by \Mref{lem:restriction}, $\cprior (Z) > 0$ and $q \defined \cprior \Rounds{\cdot | Z}$ is a positive common prior on $Z$. By \Mref{prop:belief_cell}, $p_i$ is constant on $M_i (\type_i)$ and equal to $p_i (\realizedstate)$. Conditional on any $i$-type cell in $Z$, the probability of $E \cap Z$ under $q$ is therefore $p_i (\realizedstate)$. Averaging over these cells gives $q (E \cap Z) = p_i (\realizedstate)$. Applying the same argument to $j$ yields $q (E \cap Z) = p_j (\realizedstate)$.

\item Take $E \defined M_i (\type_i)$. Every type represented in that cell is certain of $E$, and every type in $M_j (\type_j)$ assigns $E$ probability $0$. These statements also hold for the respective realized types, whose supports lie in their cells. Applying \Mref{prop:belief_cell} to their probability assessments gives the claimed higher-order beliefs. \qedhere
\end{enumerate}
\end{proof}

The state at which we apply the agreement theorem of \citet{Aumann_1976} does not have to be the state at which we compare the agents' posterior probabilities. To see this, recall from the proof of \Mref{prop:belief_cell} that if a type occurs in an agent's view, every state in $U$ at which that type occurs belongs to that view. Consequently, a meet cell in any agent's view is also a meet cell on $U$, the support of the common prior. Hence, if $M_i (\type_i)$ and $M_j (\type_j)$ have a state $\state$ in common, they coincide with the meet cell of $\state$ on $U$. By \Mref{prop:belief_cell}, it is then common knowledge at $\state$ on $U$ that agent $i$ assigns probability $p_i (\realizedstate)$ to $E$ and agent $j$ assigns probability $p_j (\realizedstate)$ to $E$. Applying Aumann's agreement theorem at $\state$ therefore establishes agreement at $\realizedstate$, even if $\realizedstate$ itself lies outside the support of the common prior.

The distinction between $U$ and the naive closure matters here. In the Paris example, $\state_\rain$ and $\state_\sun$ belong to distinct meet cells on $U$. At either of the two real states, however, Ann has the same type as at $\state_\rain$ and Bob has the same type as at $\state_\sun$. Thus, even though both real states have prior probability $0$, their inclusion in $\Naive (\States)$ places $\state_\rain$ and $\state_\sun$ in the same meet cell on the naive closure.

The converse in \Mref{thm:static}(2) establishes that the intersection condition is also necessary when we ask for agreement on \emph{every} event satisfying the belief hypothesis. In the Paris example, the event that it rains already distinguishes the two cells. In general, the separating event may depend on the agents' types as well as on Nature.\footnote{One may always use the event that the state belongs to $M_i (\type_i)$. Whether a particular asset pays a dividend, for example, need not distinguish these cells.}

With more than two agents, \Mref{thm:static}(1) implies that, among the agents satisfying \Mref{eq:forecast_belief}, all those whose realized types occur in the same meet cell on $U$ agree. A different sufficient condition for agreement among all agents is that a single agent be certain that the \emph{entire profile} of actual assessments is common belief: all assessments are then constant on that agent's meet cell, and Aumann's argument applies directly.\footnote{It suffices that one agent be certain that the actual assessments of the two agents being compared are common belief. This agent does not have to be either of the two.}

%%%%%%%%%%%%%%%%%%%%%%%%%%%%%%%%%%%%%%
%%%%%%%%%%%%%%%%%%%%%%%%%%%%%%%%%%%%%%
%%%%%%%%%%%%%%%%%%%%%%%%%%%%%%%%%%%%%%
%%%%%%%%% SUB-Section %%%%%%%%%%%%%%%%
%%%%%%%%%%%%%%%%%%%%%%%%%%%%%%%%%%%%%%
%%%%%%%%%%%%%%%%%%%%%%%%%%%%%%%%%%%%%%
%%%%%%%%%%%%%%%%%%%%%%%%%%%%%%%%%%%%%%
\subsection{The State Core and Regularity}
\label{subsec:state_core_regularity}

We now introduce the set of states that belong to the agent-dependent state space of \emph{every} agent, i.e., that are \say{in common} between all the agents. 

\begin{definition}[State Core]
\label{def:state_core}
The \emph{state core} is $\Core (\States) \defined \bigcap_{j \in \Agents} \ADStates^j$.
\end{definition}

It can be established that $\Core (\States)$ is either empty or a belief-closed state space in its own right. Now, there is one way to locate a common state in the agents' cells without computing either meet. Suppose each agent gives positive probability to the very combination of types that describes the real state. We also want to distinguish an intersection at this particular state from an intersection of the views generated by all real types.

\begin{definition}[Regular States]
\label{def:regularity}
A real state $\realizedstate \defined (\snature, \type)$ is \emph{regular} if $\typehom{i}{\realizedstate} (\tau = \type) > 0$ for every $i \in \Agents$.
\end{definition}

Regularity has an exact interpretation in terms of truth. A \emph{type event} is an event in $\Naive (\States)$ whose truth depends only on the joint type profile. Consider the following local truth condition. For every type event $F$, $\realizedstate \in \Bel_i (F)$ implies $\realizedstate \in F$. This condition holds for agent $i$ if and only if $\typehom{i}{\realizedstate} (\tau = \type) > 0$. Indeed, a type event that is false at $\realizedstate$ omits the entire realized profile. If that profile has positive probability, the event cannot have probability $1$. Conversely, if the profile has probability $0$, $i$ is certain of its complement, which is false at $\realizedstate$. Regularity imposes this truth condition on each agent at the realized situation,\footnote{\citet{Bonanno_Nehring_1998} ask for the truth of probability-$1$ beliefs and for common belief in the absence of error. Our truth condition concerns type events at the realized profile. \citet[Definition~6]{Bonanno_Nehring_1999} require positivity at the actual state for strong Harsanyi consistency. Here positivity at some state with the actual type profile suffices. These distinctions also matter in work on delusion and nonpartitional information \citep{Hellman_2013b,Geanakoplos_2021}.} where this equivalence rests on the types' beliefs alone and does not require a common prior.

With three or more agents, one can give positive probability to each opponent's realized type separately while ruling out their joint occurrence.\footnote{For instance, Ann might assign probability $\sfrac{1}{2}$ each to $(b_1, c_2)$ and $(b_2, c_1)$. She then gives positive probability to Bob having type $b_1$ and to Carol having type $c_1$, although she rules out $(b_1, c_1)$.} This explains why regularity concerns the full profile. It leaves Nature unrestricted. If both agents have a single type certain of rain at every order, the realized type profile is regular even at the state where it stays dry.

\begin{proposition}\label{prop:regularity_prior}
Given a common prior $\cprior$ on the naive closure and a real state $\realizedstate \defined (\snature, \type)$:
\begin{enumerate}[leftmargin=*,label=\arabic*)]
\item $\realizedstate$ is regular if and only if $\cprior (\tau = \type) > 0$;

\item if $\realizedstate$ is regular, the meet cells $M_i (\type_i)$ have a common state;

\item if the state core is empty, $\cprior (\States) = 0$.
\end{enumerate}
\end{proposition}

\begin{proof}
We establish the points in the order in which they are presented in the statement of the result.
\begin{enumerate}[leftmargin=*,label=\arabic*)]
\item Since $\{\tau = \type\} \subseteq \{\tau_i = \type_i\}$ for every agent $i$, \Mref{eq:prior_factorization} gives
\begin{equation}
\label{eq:profile_mass}
\typehom{i}{\realizedstate} (\tau = \type) = \frac{\cprior (\tau = \type)}{\cprior (\tau_i = \type_i)}.
\end{equation}
Since each denominator is positive, the ratio is positive for every $i$ exactly when the numerator is positive.

\item Suppose that $\realizedstate$ is regular. By (1), finiteness gives a state $\state$ of positive prior probability with the full realized type profile. The conditional belief of every realized type gives $\state$ positive mass. Thus, $\state \in c_i (\type_i) \subseteq M_i (\type_i)$ for all $i$.\footnote{Under the common prior, regularity is therefore equivalent to $\bigcap_{j \in \Agents} c_j (\type_j) \neq \emptyset$. For the converse, observe that every state in the intersection belongs to $U$ and has profile $\type$.}

\item Suppose that the state core is empty. A state of positive prior probability with a real type profile would receive positive mass from each of its real types, as in (2), and would therefore belong to every view. Hence, no real joint type cell has positive mass, and the finite union of these cells has probability $0$. \qedhere
\end{enumerate}
\end{proof}

\begin{corollary}\label{cor:regular_agreement}
Given a common prior $\cprior$ on the naive closure and a regular real state $\realizedstate \defined (\snature, \type)$, we have $p_i (\realizedstate) = p_j (\realizedstate)$ for all $i, j \in \Agents$ and every event $E \subseteq \Naive (\States)$ such that $\realizedstate \in \Bel_k \CB\{p_k = p_k (\realizedstate)\}$ for every $k \in \Agents$.
\end{corollary}

To see the role of the state space even at a regular state, make both rain and dry-weather types real for both forecasters in Paris. Give the two matching pairs equal prior mass, as in the introduction, and suppose that the realized pair consists of the two rain types. Each is certain that the other will report $1$, and this is common belief. On the full product, Ann's type cell also contains the pair in which she is the rain type and Bob is the dry-weather type. On the prior support, her cell contains only the matching rain pair. Both reports are common knowledge there. Regularity of a real state and a restriction of the state space to supported profiles are thus distinct assumptions. Overlap can also occur at a nonregular state. In the three-state example of \Sref{subsec:dialogue_examples}, the realized types share a meet cell although the prior gives their joint profile probability $0$.

%%%%%%%%%%%%%%%%%%%%%%%%%%%%%%%%%%%%%%
%%%%%%%%%%%%%%%%%%%%%%%%%%%%%%%%%%%%%%
%%%%%%%%%%%%%%%%%%%%%%%%%%%%%%%%%%%%%%
%%%%%%%%%%%%%%%%%%%%%%%%%%%%%%%%%%%%%%
%%%%%%%%%%%%%%%%%%%%%%%%%%%%%%%%%%%%%%
%%%%%%%% SECTION %%%%%%%%%%%%%%%%%%%%%
%%%%%%%%%%%%%%%%%%%%%%%%%%%%%%%%%%%%%%
%%%%%%%%%%%%%%%%%%%%%%%%%%%%%%%%%%%%%%
%%%%%%%%%%%%%%%%%%%%%%%%%%%%%%%%%%%%%%
%%%%%%%%%%%%%%%%%%%%%%%%%%%%%%%%%%%%%%
%%%%%%%%%%%%%%%%%%%%%%%%%%%%%%%%%%%%%%
\section{Dialogues}
\label{sec:dialogues_under_misalignment}

We now let the agents speak by having them simultaneously announce in every round their probabilities of the same event of Nature, with everyone hearing every report. 

Thus, let $E_0 \subseteq \SNatures$ be the event of Nature on which the agents report, with $E \defined E_0 \times \prod_{j \in \Agents} \UTypes_j$ the corresponding event in $\UStates$. Initially, each agent reports the probability given by her type. In later rounds, the agent conditions on the full history of reports whenever she assigned that history positive probability. Thus, what should Ann report about rain if she hears Bob give a forecast she was certain he would never give? Taking as our convention that she repeats her last forecast,\footnote{This convention is reminiscent of the assumption of \emph{passive beliefs} in the literature on private contracting and voluntary disclosure: e.g., see \cite{McAfee_Schwartz_1995}, \cite{Collard_Wexler_et_al_2019}, \cite{Ali_et_al_2023}. In the contracting applications, a firm receiving an unexpected offer can retain its beliefs about the offers made to other firms. Here, we specify only what the agent reports about $E$. Many different beliefs about the other agents could give rise to this report.} we then ask which conclusions about agreement depend on this convention.

%%%%%%%%%%%%%%%%%%%%%%%%%%%%%%%%%%%%%%
%%%%%%%%%%%%%%%%%%%%%%%%%%%%%%%%%%%%%%
%%%%%%%%%%%%%%%%%%%%%%%%%%%%%%%%%%%%%%
%%%%%%%%% SUB-Section %%%%%%%%%%%%%%%%
%%%%%%%%%%%%%%%%%%%%%%%%%%%%%%%%%%%%%%
%%%%%%%%%%%%%%%%%%%%%%%%%%%%%%%%%%%%%%
%%%%%%%%%%%%%%%%%%%%%%%%%%%%%%%%%%%%%%
\subsection{Reports and the Public History}
\label{subsec:dialogues_under_misalignment}

When Bob hears Ann report $1$, he asks which types of Ann would have given this answer. From the second round on, he also has to take into account what Ann had heard when she made her announcement. 

Given a finite belief-closed $\BCStates$, a \emph{history} $h$ is a finite sequence of profiles of reports, where we write $\varnothing$ for the empty history, $(h, a)$ for the history obtained by appending $a \in [0, 1]^\Agents$ to $h$, and $h^-$ for the history obtained by deleting the last profile from a nonempty $h$. Also, write $D (h)$ for the set of states in $\BCStates$ generating $h$ and $r_i (\state, h)$ for the number that agent $i$ reports with type $\tau_i (\state)$ after hearing $h$. We can evaluate this report even at an $\state$ outside $\BCStates$ provided $\typehom{i}{\state} (\BCStates) = 1$.\footnote{For instance, we can compute Ann's report at either real state in Paris using her view alone. Neither real state belongs to this view.} 

Initially, $D (\varnothing) \defined \BCStates$ and $r_i (\state, \varnothing) \defined p_i (\state) = \typehom{i}{\state} (E)$. Given that $r (\state, h) \defined (r_j (\state, h))_{j \in \Agents}$, upon hearing $a$, we retain precisely those states at which the agents would have made these announcements after $h$, from which we have
\begin{equation}
\label{eq:consistency}
D (h, a) \defined \Set{\state \in D (h) | r (\state, h) = a}.
\end{equation}
Given a nonempty history $h$, agent $i$'s next report is
\begin{equation}
\label{eq:report}
r_i (\state, h) \defined 
\begin{cases}
 \typehom{i}{\state} \Rounds{E | D (h)}, & \text{if }\typehom{i}{\state} (D (h)) > 0, \\[5pt]
 r_i (\state, h^-), & \text{if }\typehom{i}{\state} (D (h)) = 0.
 \end{cases}
\end{equation}
In the second case, we say that $h$ \emph{surprises} agent $i$. If she gave $h^-$ positive probability, the last round of announcements surprises her for the first time. Since every extension of $h$ also has probability $0$ for her, under \Mref{eq:report} she repeats her last forecast in every subsequent round.\footnote{For a history that the agent actually observes, $r_i (\state, h^-)$ is her entry in the last profile of reports. Writing the rule in this way also defines her report after a hypothetical history in which her type would have announced a different probability.}

At a state $\state$ at which every agent's belief is supported in $\BCStates$, the \emph{dialogue} starts with the types' initial forecasts. Write $h^0 \defined \varnothing$ and, for each round $m \in \Naturals$, let $a^m \defined r (\state, h^{m - 1})$ and $h^m \defined (h^{m - 1}, a^m)$. For real $\state$, we take $\BCStates = \Naive (\States)$ unless otherwise stated. The dialogue \emph{terminates in agreement} if the reports eventually remain constant and equal across agents. The agents \emph{disagree forever} if the reports eventually remain constant with at least two distinct reports. Since the consistency sets and the reports depend on the chosen $\BCStates$, when comparing two such sets we write $D_{\BCStates} (h)$ and $r_{i, \BCStates} (\state, h)$.

\begin{lemma}\label{lem:invariance}
Given finite belief-closed $\BCStates \subseteq \BCStates'$:
\begin{enumerate}[leftmargin=*,label=\arabic*)]
\item $D_{\BCStates} (h) = \BCStates \cap D_{\BCStates'} (h)$ for every history $h$;

\item $r_{i, \BCStates} (\state, h) = r_{i, \BCStates'} (\state, h)$ for every agent $i$, every state $\state$ with $\typehom{i}{\state} (\BCStates) = 1$ and every history $h$;

\item the dialogues on $\BCStates$ and $\BCStates'$ coincide at every state at which every agent's belief is supported in $\BCStates$.
\end{enumerate}
\end{lemma}

\begin{proof}
We establish (1) and (2) jointly by induction on the length $m$ of $h$.
\begin{itemize}[leftmargin=*]
\item {[$m = 0$]} Both claims hold at the empty history.

\item {[$m \geq 0$]} Suppose both hold at $h$. Since every type at a state of $\BCStates$ has its belief supported in $\BCStates$, \Mref{eq:consistency} gives $D_{\BCStates} (h, a) = \BCStates \cap D_{\BCStates'} (h, a)$ for every $a$. Hence, a type whose belief is supported in $\BCStates$ gives these two sets the same probability and, if positive, conditions on them in the same way. Otherwise, the preceding reports coincide by the induction hypothesis. By \Mref{eq:report}, the next reports coincide as well.
\end{itemize}
Thus, what is written above establishes the induction. As for (3), applying (2) successively to the realized types gives identical dialogues.
\end{proof}

\begin{proposition}\label{prop:termination}
Given a finite belief-closed $\BCStates$ and a state $\realizedstate \defined (\snature, \type)$ at which all the agents' beliefs are supported in $\BCStates$, under \Mref{eq:report}:
\begin{enumerate}[leftmargin=*,label=\arabic*)]
\item $D (h^m)$ contains $\Set{\state \in \BCStates | \tau (\state) = \type}$ at every round $m$;

\item the dialogue at $\realizedstate$ eventually becomes stationary.
\end{enumerate}
\end{proposition}

\begin{proof}
	We establish the points in the order in which they are presented in the statement of the result. As for (1), at a fixed history, each report depends only on the agent's type. Every state in $\BCStates$ with the realized type profile therefore produces the realized history, by induction on its length.
	\begin{itemize}[leftmargin=*]
	\item {[$m = 0$]} Every state in $\BCStates$ produces the empty history.

	\item {[$m \geq 0$]} If every state in $\BCStates$ with the realized type profile produces $h^m$, each such state produces the realized reports after $h^m$.
	\end{itemize}
	Thus, what is written above establishes the induction. As for (2), along this history the consistency sets decrease in the finite set $\BCStates$. They have a last strict decrease, if any, and thereafter equal a fixed set $D$. From that point on, a type assigning $D$ positive probability always reports its conditional probability of $E$ given $D$. A type assigning $D$ zero probability repeats its last report. The resulting profile is stationary.\footnote{In Paris, both real states remain consistent with the entire dialogue. Neither forecaster assigns positive probability to either of them.}
\end{proof}

What can Ann conclude from the reports she hears? At a real state $\realizedstate \defined (\snature, \type)$, keep the states in her view at which she has type $\type_\Ann$ and would have heard these reports. More generally, after round $m$, the corresponding set for agent $i$ is
\begin{equation*}
\mathcal{I}^{m}_i (\realizedstate) \defined c_i (\type_i) \cap D_{\ADStates^i} (h^m).
\end{equation*}
Within a fixed view, each agent observes her type and the history. Her updated information cells are therefore the nonempty intersections of her type cells with the sets of states generating particular histories. The event $D_{\BCStates} (h^m)$ is a union of updated information cells for every agent. At every state in this event, the history is common knowledge in the updated partitional structure on $\BCStates$. In particular, if $\mathcal{I}^{m}_i (\realizedstate)$ is nonempty, every state in it represents the history that $i$ actually heard. If it is empty, the observation still occurs at the real state. No state in her view with her type explains it.

By \Mref{lem:invariance}, $\mathcal{I}^{m}_i (\realizedstate)$ can equally be found by intersecting $c_i (\type_i)$ with the consistency set on the full closure. Under a positive common prior, every state of $c_i (\type_i)$ has positive probability under $i$'s belief. A history then has positive probability for $i$ exactly when $\mathcal{I}^{m}_i (\realizedstate)$ is nonempty. Without such a prior the set can be nonempty and still have probability $0$. In Paris, both agents hear the reports even though neither view contains a state that generates them.\footnote{Hearing one's own announcement cannot be the first surprise. Conditional on the preceding history and her type, an agent can anticipate the announcement she herself will make.}

%%%%%%%%%%%%%%%%%%%%%%%%%%%%%%%%%%%%%%
%%%%%%%%%%%%%%%%%%%%%%%%%%%%%%%%%%%%%%
%%%%%%%%%%%%%%%%%%%%%%%%%%%%%%%%%%%%%%
%%%%%%%%% SUB-Section %%%%%%%%%%%%%%%%
%%%%%%%%%%%%%%%%%%%%%%%%%%%%%%%%%%%%%%
%%%%%%%%%%%%%%%%%%%%%%%%%%%%%%%%%%%%%%
%%%%%%%%%%%%%%%%%%%%%%%%%%%%%%%%%%%%%%
\subsection{When Agreement Follows}
\label{subsec:dialogue_results}

Suppose Ann is surprised by Bob's first forecast. Whether she repeats her own forecast or changes it may determine whether Bob is surprised in the next round. 

To examine the role of our convention, we allow each agent $i$ to report any number $\rho_i (\tau_i (\state), h) \in [0, 1]$ in the second line of \Mref{eq:report}. We call $\rho = (\rho_j)_{j \in \Agents}$ a \emph{reporting rule following a surprise}. We fix the rule for all types and histories and use it on every finite belief-closed $\BCStates$, where the first reports and the reports following histories of positive probability are determined as before. Now, two observations from \Sref{subsec:dialogues_under_misalignment} continue to hold for every such rule. First, \Mref{lem:invariance} still applies, since the same type facing the same history uses the same rule on either set. Second, all states with the same type profile generate the same dialogue. The reports can keep changing. In Paris, if each agent reports $1$ minus her previous forecast whenever she is surprised, the reports alternate between $(1, 0)$ and $(0, 1)$.\footnote{Although the forecasts differ in every round, they never become stationary. Thus, the dialogue satisfies neither of the two definitions in the preceding subsection.}

Along any dialogue the sets $D (h^m)$ decrease in the finite set $\BCStates$ and eventually coincide with a fixed set $D$, the \emph{terminal consistency set}. To compare the reports at two successive rounds we use the following observation.

\begin{lemma}
\label{lem:terminal}
Given a finite belief-closed $\BCStates$, a positive common prior $q$ on $\BCStates$, a reporting rule following a surprise, a state at which every agent's belief is supported in $\BCStates$ and a round $m$ such that $D (h^m) = D (h^{m + 1}) \defined \bar D$, we have
\begin{equation}
\label{eq:terminal}
a_i^{m + 1}q (\bar D) = q (E \cap \bar D)
\end{equation}
for every $i \in \Agents$.
\end{lemma}

\begin{proof}
Let $i \in \Agents$ be arbitrary. Since the reports in round $m + 1$ eliminate no state in $\bar D$, agent $i$ reports $a_i^{m + 1}$ throughout $\bar D$. Consider a type cell $c$ of $i$ with $q (\bar D \cap c) > 0$. The type in $c$ assigns the history through round $m$ positive probability and reports $q \Rounds{E | \bar D \cap c}$. Hence, $a_i^{m + 1}q (\bar D \cap c) = q (E \cap \bar D \cap c)$. If $q (\bar D \cap c) = 0$, both sides are $0$ whatever the agent reports. Summing over $i$'s type cells gives \Mref{eq:terminal}.\footnote{In particular, when $q (\bar D) = 0$, \Mref{eq:terminal} places no restriction on the reports. The consistency set can have probability $0$ even when it contains the actual state.}
\end{proof}

\begin{proposition}
\label{prop:agreement}
Given a regular real state $\realizedstate \defined (\snature, \type)$ and a reporting rule following a surprise:
\begin{enumerate}[leftmargin=*,label=\arabic*)]
\item every agent assigns positive probability to the observed history at every finite round;

\item for every $i \in \Agents$ and $m \in \Naturals_0$, the set $\mathcal{I}^{m}_i (\realizedstate)$ is nonempty, and $h^m$ is common knowledge within $\ADStates^i$ after round $m$ at every state in $\mathcal{I}^{m}_i (\realizedstate)$;

\item if $\Naive (\{\tau = \type\})$, the naive closure of the realized joint type cell, admits a positive common prior, the dialogue terminates in agreement.
\end{enumerate}
\end{proposition}

\begin{proof}
We establish the points in the order in which they are presented in the statement of the result.
\begin{enumerate}[leftmargin=*,label=\arabic*)]
\item Every state with the realized type profile generates the actual history. By regularity, each agent gives this profile positive probability. Hence, each gives every observed history positive probability.

\item Let $i \in \Agents$ and $m \in \Naturals_0$ be arbitrary. By regularity, some state in $\supp \typehom{i}{\realizedstate}$ has the realized profile. It lies in $c_i (\type_i)$ and, by \Mref{lem:invariance}, generates $h^m$ in $\ADStates^i$. Thus, $\mathcal{I}^{m}_i (\realizedstate)$ is nonempty. Since $D_{\ADStates^i} (h^m)$ is a union of updated information cells for every agent, $h^m$ is common knowledge at every state in this set under the partitions after round $m$.

\item Take $\BCStates \defined \Naive (\{\tau = \type\})$. By \Mref{lem:invariance}, the dialogue on $\BCStates$ is the same as on $\Naive (\States)$. Under a positive common prior $q$ on $\BCStates$, the realized joint type cell has positive probability by the calculation in \Mref{eq:profile_mass} applied on $\BCStates$. The terminal consistency set $D$ contains this cell. Hence, \Mref{eq:terminal} gives $a_i^{m + 1} = q \Rounds{E | D}$ for every agent $i$ and all sufficiently large $m$. \qedhere
\end{enumerate}
\end{proof}

Ann may rule out Bob's actual type and still be able to account for everything he says. For agreement, it suffices that one of them can do so.

\begin{theorem}\label{thm:surprises}
Given a common prior under misalignment, a real state $\realizedstate$ and a reporting rule following a surprise:
\begin{enumerate}[leftmargin=*,label=\arabic*)]
\item if at least one agent assigns positive probability to the observed history at every finite round, the dialogue terminates in agreement;

\item if the dialogue fails to terminate in agreement, there is a finite round at which the common prior and every agent's realized type assign probability $0$ to the observed history.
\end{enumerate}
\end{theorem}

\begin{proof}
	Let $D$ be the terminal consistency set on $\Naive (\States)$, and take a round at which the consistency set has reached $D$. If $\cprior (D) > 0$, \Mref{eq:terminal} implies that all agents report $\cprior \Rounds{E | D}$ from some finite round on. If $\cprior (D) = 0$, the common prior assigns probability $0$ to the history through that round. Since every individual type cell has positive prior probability, conditioning on any such cell also gives $D$ probability $0$. Thus, every agent is surprised by the history through that round. We establish the points in the order in which they are presented in the statement of the result.
\begin{enumerate}[leftmargin=*,label=\arabic*)]
\item We proceed by proving the contrapositive. Suppose that the dialogue fails to terminate in agreement. Then, $\cprior (D) = 0$ and, by what is written above, every agent assigns probability $0$ to the history through some finite round.

\item Suppose that the dialogue fails to terminate in agreement. Then, $\cprior (D) = 0$, and what is written above establishes the claim. \qedhere
\end{enumerate}
\end{proof}

In \Mref{prop:agreement}, we require a positive common prior only on the naive closure of the realized joint type cell. By \Mref{lem:restriction}, a common prior on the full closure supplies such a prior. The latter assumption also allows us to apply \Mref{thm:surprises} at a nonregular state.\footnote{In forming $\Naive (\{\tau = \type\})$, we retain all realizations of Nature consistent with the type profile. The analyst does not have to specify which of these occurred.}

Whether Ann can account for everything Bob says may depend on how he responds to a surprise. When can we conclude that the agents will agree without specifying how they respond?\footnote{If all agents report the same fixed number whenever they are surprised, agreement follows at every real state. Either some agent is never surprised or, after finitely many rounds, all agents have been surprised and report the prescribed number.}

Recall that $U = \supp \cprior$. At any state $\state \in U$, each agent assigns positive probability to $\state$ and hence to every history generated there. Since $U$ is belief-closed, we can compute all these dialogues on $U$ by \Mref{lem:invariance}. In computing the reports on $U$, we therefore never use the second line of \Mref{eq:report}. Thus, the entire sequence of reports at $\state$, denoted by $d_E (\state)$, is independent of the rule following a surprise. Since every type represented on the full closure assigns probability $1$ to $U$, changing the rule cannot affect who is surprised first or when. Until someone is surprised, the agents condition on the same sets of states in $U$ under every rule.

Fix $\realizedstate \defined (\snature, \type) \in \States$. The set of dialogues that agent $i$ can account for with her realized type is $d_E (c_i (\type_i)) \defined \Set{d_E (\state) | \state \in c_i (\type_i)}$.\footnote{The set depends on the event. For example, if $U \subseteq E$, the only dialogue in any of these sets has every agent report $1$ in every round.}

\begin{proposition}\label{prop:robust_dialogue}
	Given a common prior under misalignment and a real state $\realizedstate \defined (\snature, \type)$, the dialogue terminates in agreement under every reporting rule following a surprise if and only if
\begin{equation*}
\bigcap_{j \in \Agents} d_E (c_j (\type_j)) \neq \emptyset.
\end{equation*}
\end{proposition}

\begin{proof}
	$[\Leftarrow]$ Suppose that $d$ belongs to the intersection. For each agent $i$, take $\state_i \in c_i (\type_i)$ such that $d_E (\state_i) = d$.
	\begin{itemize}[leftmargin=*]
	\item {[$m = 0$]} Agent $i$ has the same type at $\realizedstate$ and $\state_i$, so she makes the same first report at both states.

	\item {[$m \geq 0$]} If the first $m$ rounds at $\realizedstate$ coincide with those of $d$, she gives this history positive probability since she gives $\state_i$ positive probability. She therefore makes the same next report at both states.
	\end{itemize}
	Thus, what is written above establishes the induction. Hence, the agents generate $d$ at $\realizedstate$ under every rule. No one is surprised, and agreement follows from \Mref{thm:surprises}(1).

%%%

	\noindent $[\Rightarrow]$ We proceed by proving the contrapositive. First, observe that if no one is ever surprised, the sets $\mathcal{I}^{m}_i (\realizedstate)$ are nonempty for every $i$ and $m$. For each $i$ they are nested and finite, so some $\state_i \in c_i (\type_i)$ generates the entire observed dialogue. Thus, this dialogue belongs to the intersection. Suppose that the intersection is empty. Choose distinct numbers $\lambda_i \in (0, 1)$, one for each agent, that differ from every $\cprior \Rounds{E | A}$ with $\emptyset \neq A \subseteq U$. This is possible since $U$ is finite. Let each agent $i$ report $\lambda_i$ whenever she is surprised. By the preceding argument, someone must be surprised. Her next report cannot occur at any state in $U$, since no agent is surprised at a state in $U$, every report there being a conditional probability of the indicated form. The history including this report therefore surprises everyone. From the following round on, the agents report their distinct numbers forever.
\end{proof}

Regularity guarantees that some state in $U$ has the realized type profile. This one state then accounts for the entire dialogue for every agent. In \Mref{prop:robust_dialogue}, the agents can account for the same dialogue at different states.\footnote{In set notation, $d_E (\bigcap_i c_i (\type_i)) \subseteq \bigcap_i d_E (c_i (\type_i))$. In \Mref{ex:three_dialogue}, the set on the left is empty and the one on the right is nonempty.}

%%%%%%%%%%%%%%%%%%%%%%%%%%%%%%%%%%%%%%
%%%%%%%%%%%%%%%%%%%%%%%%%%%%%%%%%%%%%%
%%%%%%%%%%%%%%%%%%%%%%%%%%%%%%%%%%%%%%
%%%%%%%%% SUB-Section %%%%%%%%%%%%%%%%
%%%%%%%%%%%%%%%%%%%%%%%%%%%%%%%%%%%%%%
%%%%%%%%%%%%%%%%%%%%%%%%%%%%%%%%%%%%%%
%%%%%%%%%%%%%%%%%%%%%%%%%%%%%%%%%%%%%%
\subsection{Disagreement before Communication}
\label{subsec:initial_disagreement}

Suppose again that Ann is certain that her probability of rain is common belief and Bob is equally certain that his is common belief. If their assessments differ, \Mref{thm:static} implies that their meet cells are disjoint. Can they nevertheless learn from one another's forecasts without either agent ever hearing a report she had ruled out?

\begin{proposition}\label{prop:initial_disagreement}
Given $\Agents = \{\Ann, \Bob\}$, a common prior under misalignment and a real state $\realizedstate \defined (\snature, \type)$ with $\realizedstate \in \Bel_i \CB\{p_i = p_i (\realizedstate)\}$ for both $i \in \Agents$, and a round $m \in \Naturals$, if neither agent is surprised through round $m$, both repeat their initial forecasts throughout these $m$ rounds.
\end{proposition}

\begin{proof}
Consider the dialogues at the states of $M_\Ann (\type_\Ann)$. This cell is belief-closed and contained in $U$, so every agent conditions on each observed history within the cell.
\begin{itemize}[leftmargin=*]
\item {[$k = 2$]} By \Mref{prop:belief_cell}, Ann reports $p_\Ann (\realizedstate)$ throughout the cell in the first round. Therefore, Bob can anticipate Ann's first report at every state in the cell. Since he also knows his own report, he learns nothing in the first round and repeats his forecast in the second.

\item {[$k \geq 2$]} Suppose that in round $k$ agent $i$ repeats her preceding forecast throughout $M_\Ann (\type_\Ann)$. The other agent, $j$, has already heard $i$'s preceding forecast. At every state in the cell, $j$ can therefore infer both reports in round $k$ from $j$'s type and the history through round $k - 1$. Hearing these reports leaves $j$'s conditional belief unchanged, so $j$ repeats the same forecast in round $k + 1$.
\end{itemize}
Thus, what is written above establishes the induction. Hence, throughout $M_\Ann (\type_\Ann)$ Bob repeats his preceding forecast in every even round and Ann in every odd round after the first. Throughout $M_\Bob (\type_\Bob)$, the roles are reversed. If neither agent is surprised through round $m$, both $\mathcal{I}^{m}_\Ann (\realizedstate)$ and $\mathcal{I}^{m}_\Bob (\realizedstate)$ are nonempty. Thus, some state in $M_\Ann (\type_\Ann)$ and some state in $M_\Bob (\type_\Bob)$ generate the same observed history through round $m$. In each round after the first, one cell implies that Ann repeats her preceding forecast and the other that Bob repeats his. Hence, both repeat their initial forecasts throughout these $m$ rounds.
\end{proof}

\begin{corollary}\label{cor:initial_disagreement}
Given the assumptions of \Mref{prop:initial_disagreement}, if $p_\Ann (\realizedstate) \neq p_\Bob (\realizedstate)$, at least one agent is surprised after finitely many rounds, irrespective of the reporting rule following a surprise.
\end{corollary}

In Paris, the initial forecasts surprise both agents. What if Ann and Bob can each account for the other's first forecast but disagree about what the other will learn from the exchange?

\begin{example}\label{ex:second_round_surprise}
	Let $a_0$ and $b_0$ be Ann's and Bob's only real types. Give each of the following four type profiles prior probability $\sfrac{1}{4}$. The second row gives the probability of rain conditional on each profile.
\begin{equation*}
\begin{array}{lcc@{\qquad}cc}
 \text{Type profile} & (a_0, b_1) & (a_0, b_2) & (a_1, b_0) & (a_2, b_0)\\
 \text{Probability of rain} & \sfrac{2}{3} & 0 & \sfrac{1}{3} & 1
	\end{array}
\end{equation*}
	Ann's view consists of the supported states with the first two profiles. Bob's consists of those with the last two. Ann assigns rain probability $\sfrac{1}{3}$ throughout her view and Bob assigns it probability $\sfrac{2}{3}$ throughout his. Thus, both satisfy \Mref{eq:forecast_belief}.\footnote{For example, conditional on $a_0$ the two profiles in Ann's view are equally likely. Her initial probability of rain is therefore $(\sfrac{2}{3} + 0)/2 = \sfrac{1}{3}$.} Neither agent is surprised by the first reports $(\sfrac{1}{3}, \sfrac{2}{3})$: Ann concludes that Bob has type $b_1$ and raises her probability of rain to $\sfrac{2}{3}$, Bob concludes that Ann has type $a_1$ and lowers his probability to $\sfrac{1}{3}$, and they have exchanged forecasts. Now, what did Ann expect Bob to report in the second round? In her view, Bob could anticipate her first forecast. Having heard him report $\sfrac{2}{3}$, she is therefore certain he will repeat it. For the same reason, Bob is certain that Ann will repeat $\sfrac{1}{3}$. The second pair of reports, $(\sfrac{2}{3}, \sfrac{1}{3})$, surprises both of them. The first two rounds are the same under every rule. Under \Mref{eq:report}, they continue to announce $(\sfrac{2}{3}, \sfrac{1}{3})$.
\end{example}

With a third agent, Bob can learn from Carol's report even if he can anticipate Ann's. Indeed, the next example shows both why \Mref{prop:initial_disagreement} requires two agents and how the condition in \Mref{prop:robust_dialogue} can hold when the agents' views have empty intersection.

\begin{example}
\label{ex:three_dialogue}
Let $a_0, b_0, c_0$ be the only real types of Ann, Bob and Carol, respectively. Give equal prior probability to the six profiles below, with the indicated conditional probabilities of rain.
	\begingroup
	\small
	\setlength{\arraycolsep}{3pt}
\begin{equation*}
\begin{array}{@{}lcccc@{\qquad}cc@{}}
 \text{Type profile} & (a_0, b_1, c_1) & (a_0, b_1, c_2) & (a_0, b_2, c_1) & (a_0, b_2, c_2) & (a_1, b_0, c_0) & (a_2, b_0, c_0)\\
 \text{Probability of rain} & \sfrac{2}{3} & 1 & 1 & 0 & \sfrac{2}{3} & 1
	\end{array}
\end{equation*}
\endgroup
Ann's view consists of the supported states with the first four profiles. Bob and Carol share the view consisting of the supported states with the last two profiles. Each agent's type is constant throughout her own view, so all three satisfy \Mref{eq:forecast_belief}. Now, the first reports are $(\sfrac{2}{3}, \sfrac{5}{6}, \sfrac{5}{6})$. In Ann's view, $b_1$ and $c_1$ assign rain probability $\sfrac{5}{6}$, whereas $b_2$ and $c_2$ assign it probability $\sfrac{1}{2}$. Thus, Ann infers that the profile is $(a_0, b_1, c_1)$. Bob and Carol know within their view that $a_1$ assigns rain probability $\sfrac{2}{3}$ and $a_2$ assigns it probability $1$. They infer from Ann's report that the profile is $(a_1, b_0, c_0)$. Conditional on either of the two inferred profiles, the probability of rain is $\sfrac{2}{3}$. From the second round on, all three report $\sfrac{2}{3}$ at both profiles and at the real state. Nobody is ever surprised.\footnote{At $(a_0, b_1, c_1)$ it is Carol's report that allows Bob to rule out $c_2$. At $(a_1, b_0, c_0)$ Bob learns from Ann. Hence, the same revision of Bob's probability has a different explanation in the two views.}
\end{example}

%%%%%%%%%%%%%%%%%%%%%%%%%%%%%%%%%%%%%%
%%%%%%%%%%%%%%%%%%%%%%%%%%%%%%%%%%%%%%
%%%%%%%%%%%%%%%%%%%%%%%%%%%%%%%%%%%%%%
%%%%%%%%% SUB-Section %%%%%%%%%%%%%%%%
%%%%%%%%%%%%%%%%%%%%%%%%%%%%%%%%%%%%%%
%%%%%%%%%%%%%%%%%%%%%%%%%%%%%%%%%%%%%%
%%%%%%%%%%%%%%%%%%%%%%%%%%%%%%%%%%%%%%
\subsection{Learning from the Announcements}
\label{subsec:dialogue_examples}

We return to \Mref{eq:report} and compare the four dialogues about rain in \Sref{tab:comparison}. For each dialogue, we specify the states of positive prior probability and the types each agent can actually have. Conditioning on the states with a particular type gives its belief. The real type sets determine which profiles we evaluate, including profiles absent from the prior support. The same label can refer to different types in different examples.

\paragraph{Learning Ann's type} This is the example of the claim on rain at the beginning of the introduction. Let Ann's only real type be $a_1$ and Bob's only real type be $b_1$. Put probability $\sfrac{1}{2}$ on each of $\state^1 \defined (\rain, a_1, b_1)$ and $\state^2 \defined (\sun, a_2, b_1)$, where $a_2$ is an imaginary type of Ann. Bob's type occurs at both states, so his information cell connects them in the two agents' common view. Ann at $a_1$ assigns rain probability $1$ and Bob gives it $\sfrac{1}{2}$. Ann is certain that Bob has type $b_1$, which allows her to report either $1$ or $0$. Thus, her initial certainty about her own report falls short of \Mref{eq:forecast_belief}. On hearing $1$, Bob rules out $a_2$ and both report $1$ from the second round on. The same dialogue occurs at the real state $(\sun, a_1, b_1)$, where the weather contradicts Ann's initial certainty. The prior gives that state probability $0$ and its joint type profile probability $\sfrac{1}{2}$.

\paragraph{Weather in Paris} In \Mref{ex:misalignment}, Ann reports $1$ and Bob reports $0$. Ann had been certain that it was common belief she would report $1$. Bob had held the corresponding belief about his report of $0$. Ann's view contains only a state generating $(1, 1)$, and Bob's contains only a state generating $(0, 0)$. Both hear $(1, 0)$. There is no state in either view that generates this pair. Both repeat their forecasts by \Mref{eq:report}. If the reporting rule after a null history instead prescribed $\sfrac{1}{2}$, the very same types would agree from the second round on.

\paragraph{A Common Cell and an Impossible History} Give equal prior mass to
\begin{equation*}
\state^1 \defined (\rain, a_1, b_1), \qquad \state^2 \defined (\sun, a_2, b_1), \quad \text{ and } \quad \state^3 \defined (\sun, a_2, b_2).
\end{equation*}
Only $a_1$ and $b_2$ are real. Both views contain all three states. Bob's type $b_1$ connects $\state^1$ and $\state^2$, and Ann's type $a_2$ connects $\state^2$ and $\state^3$, so all three states belong to one meet cell. Ann at $a_1$ assigns rain probability $1$ and expects Bob to report $\sfrac{1}{2}$. Bob at $b_2$ assigns rain probability $0$ and expects Ann to report $0$. Each rules out the first pair $(1, 0)$ and repeats the initial report forever. Across the shared cell, Ann's probabilities are $1, 0, 0$ and Bob's are $\sfrac{1}{2}, \sfrac{1}{2}, 0$. By \Mref{prop:belief_cell}, neither agent was certain that her initial forecast was common belief. The overlap condition in \Mref{thm:static} holds here, but its hypothesis on higher-order beliefs fails.\footnote{The same first pair occurs in Paris. There each agent is certain that the other will report the very probability she herself assigns. Here Ann expects Bob to report $\sfrac{1}{2}$.}

\paragraph{Aligned Paris Example} Keep the two supported states $\state_\rain, \state_\sun$ and the four types from \Mref{ex:misalignment}, giving each state prior probability $\sfrac{1}{2}$. Admit both weather types for both agents, so $\Types_\Ann \defined \{a_\rain, a_\sun\}$ and $\Types_\Bob \defined \{b_\rain, b_\sun\}$. This type space is aligned. Both views equal $\{\state_\rain, \state_\sun\}$, yet at the pair $(a_\rain, b_\sun)$ Ann's meet cell is $\{\state_\rain\}$ and Bob's is $\{\state_\sun\}$. Again, they report $(1, 0)$ in every round. The enlarged type sets also admit $(a_\rain, b_\rain)$ and $(a_\sun, b_\sun)$, two regular profiles at which they agree. Thus, enlarging the sets of real types adds occasions for agreement and leaves the disagreement at $(a_\rain, b_\sun)$ intact.

\begin{table}[htbp]
	\centering
	\small
	\begin{tabularx}{\linewidth}{@{}X c l c c@{}}
		\toprule
		Dialogue & $\cprior (\tau = \type)$ & Initial meet cells & Round 1 & Later rounds\\
		\midrule
		Learning Ann's type & $\sfrac{1}{2}$ & Same two states & $(1, \sfrac{1}{2})$ & $(1, 1)$\\
		Paris & $0$ & Disjoint singletons & $(1, 0)$ & $(1, 0)$\\
		Common cell, impossible history & $0$ & Same three states & $(1, 0)$ & $(1, 0)$\\
		Aligned Paris example & $0$ & Disjoint singletons & $(1, 0)$ & $(1, 0)$\\
		\bottomrule
	\end{tabularx}
	\caption{Prior probability of the realized type profile, meet cells of the realized types in their own views, and reports about rain under \Mref{eq:report}.}\label{tab:comparison}
\end{table}

The comparison of the two versions of the Paris example extends to any dialogue. Fix the event of Nature and the reporting rule following a surprise. For each agent $i$, admit as real every type of $i$ represented on the naive closure. That is, let
\begin{equation*}
\Types_i^+ \defined \Set{\tau_i (\state) | \state \in \Naive (\States)}
 \qquad\text{and}\qquad
 \States^+ \defined \SNatures \times \prod_{j \in \Agents} \Types_j^+ .
\end{equation*}
Every type so admitted assigns probability $1$ to $\Naive (\States) \subseteq \States^+$. Thus, the enlarged type space is aligned. If $\cprior$ is a positive common prior on $\Naive (\States)$, extend it by zero to $\States^+$. Every individual type cell on $\States^+$ meets $\Naive (\States)$, so it retains its positive probability and its conditional belief. The extension is therefore a positive common prior. By \Mref{lem:invariance}, the dialogue at every original real state is unchanged. Hence, the qualification concerning histories of probability $0$ in \Mref{thm:surprises}(2) matters also for aligned type spaces.\footnote{Under alignment, at least one real profile has positive prior probability. Under misalignment, the prior may give the set of all real profiles probability $0$.}

\begin{example}\label{ex:coincidence}
	Both agents can be surprised and agree under a positive common prior. Give equal probability to $(\rain, a_1, b_1)$, $(\sun, a_2, b_1)$ and $(\rain, a_2, b_2)$. Here $\Types_\Ann \defined \{a_1\}$ and $\Types_\Bob \defined \{b_1, b_2\}$. The types $a_2$ and $b_1$ each occur at one rain state and one dry state, so both give rain probability $\sfrac{1}{2}$. At $(a_1, b_2)$ Ann is certain of rain but expects Bob at $b_1$ to report $\sfrac{1}{2}$. Bob at $b_2$ is also certain of rain but expects Ann at $a_2$ to report $\sfrac{1}{2}$. Both assign probability $0$ to the first pair of reports $(1, 1)$. Under \Mref{eq:report} both continue to report $1$. Although the first pair of reports also has probability $0$ under the common prior, the agents agree. This gives a counterexample to the converse of \Mref{thm:surprises}(1).
\end{example}

In Paris, no state in Ann's view accounts for Bob's report of $0$. On the full naive closure, the event that Ann has her actual type and hears Bob report $0$ contains the actual state, although the common prior assigns it probability $0$. To describe how Ann revises her beliefs about Bob, we would have to specify how she comes to consider a type outside her original view.\footnote{One could specify conditional beliefs on the full naive closure and ask which restrictions on the agents' beliefs following a surprise suffice for agreement. For conditional probability systems and related approaches, see \citet{Renyi_1955}, \citet[Section~5]{Myerson_1986}, \citet[Section~3.2]{Hammond_1994} and \citet[Section~3]{Halpern_2010}. For an agreement theorem with lexicographic priors, see \citet[Theorem~1]{Bach_Perea_2013}.} A reporting rule tells us only what Ann says about the weather.

%%%%%%%%%%%%%%%%%%%%%%%%%%%%%%%%%%%%%%
%%%%%%%%%%%%%%%%%%%%%%%%%%%%%%%%%%%%%%
%%%%%%%%%%%%%%%%%%%%%%%%%%%%%%%%%%%%%%
%%%%%%%%%%%%%%%%%%%%%%%%%%%%%%%%%%%%%%
%%%%%%%%%%%%%%%%%%%%%%%%%%%%%%%%%%%%%%
%%%%%%%% SECTION %%%%%%%%%%%%%%%%%%%%%
%%%%%%%%%%%%%%%%%%%%%%%%%%%%%%%%%%%%%%
%%%%%%%%%%%%%%%%%%%%%%%%%%%%%%%%%%%%%%
%%%%%%%%%%%%%%%%%%%%%%%%%%%%%%%%%%%%%%
%%%%%%%%%%%%%%%%%%%%%%%%%%%%%%%%%%%%%%
%%%%%%%%%%%%%%%%%%%%%%%%%%%%%%%%%%%%%%
\section{Bets}
\label{sec:bets}

Return to the claim on rain. Suppose Ann buys from Bob a claim paying $1$ unit if it rains and $0$ otherwise. At a price $\kappa$, the expected transfers at $\realizedstate$ are $p_\Ann (\realizedstate) - \kappa$ and $\kappa - p_\Bob (\realizedstate)$, where $p_\Ann$ and $p_\Bob$ give Ann's and Bob's probabilities of rain. In the first example of \Sref{tab:comparison}, $p_\Ann (\realizedstate) = 1$ and $p_\Bob (\realizedstate) = \sfrac{1}{2}$. At $\kappa = \sfrac{3}{4}$, each expects to gain $\sfrac{1}{4}$. On hearing Ann report $1$, Bob raises his valuation to $1$ and would now refuse to sell at the original price.\footnote{Suppose instead that Bob learns only that Ann would buy at $\sfrac{3}{4}$: of the two types of Ann in his view, only $a_1$ would buy. Hence, Bob makes the same inference from Ann's willingness to buy as from her report.} Their initial willingness to trade occurred at a regular state.

A question about willingness to bet has to specify whose willingness the agents are considering. In particular, Ann's positive expected transfer is one event, whereas everyone's willingness to accept the bet is another. For the general result, a \emph{bet} is a family of transfers $\gamma = (\gamma_j)_{j \in \Agents}$ that may depend on the whole state, i.e., $\gamma_i : \Naive (\States) \to \Reals$ for every $i \in \Agents$, with the transfers summing to $0$ at every state, a family that includes bets on Nature by composition with the projection onto $\SNatures$: we say that an agent \emph{accepts} a bet if her expected transfer is nonnegative, and that she \emph{strictly gains} if it is positive.\footnote{A transfer contingent on a type may be difficult to verify. Such bets allow us to test the consistency of beliefs on a specified domain \citep{Morris_1994,Samet_1998,Feinberg_2000}. For related characterizations of common priors through bets, see \citet{Heifetz_2006} and \citet{Hellman_Pinter_2022}. Under misalignment, a transfer contingent on types has a further feature: Ann may value it because she believes that Bob has a particular type, and if that type is imaginary, the payment she expects can never be made at a real state.}

Now, fix a bet $\gamma$ and let $g_i (\state) \defined \EV^{\typehom{i}{\state}} [\gamma_i]$ be agent $i$'s expected transfer at $\state$. Given that the event that $i$ strictly gains is $\{g_i > 0\} \defined \Set{\state \in \Naive (\States) | g_i (\state) > 0}$, we write
\begin{equation*}
A \defined \bigcap_{j \in \Agents}\{g_j \geq 0\}
\end{equation*}
for the event that all agents accept. Thus, $\realizedstate \in \Bel_i \CB (A)$ means that $i$ is certain that everyone's willingness to accept the bet is common belief, whereas $\realizedstate \in \Bel_i \CB\{g_i > 0\}$ means that she is certain that her own strict expected gain is common belief. We first consider the former.

\begin{proposition}\label{prop:no_bet}
Given a common prior under misalignment, a zero-sum bet $\gamma$, a real state $\realizedstate$ and an agent $i$, if $\realizedstate \in \Bel_i \CB (A)$, then $g_i (\realizedstate) = 0$.
\end{proposition}

\begin{proof}
Write $\realizedstate \defined (\snature, \type)$ and let $M \defined M_i (\type_i)$. By \Mref{prop:belief_cell}, $M \subseteq A$. By \Mref{lem:restriction}, $q \defined \cprior \Rounds{\cdot | M}$ is a positive common prior on $M$. For every $j$, the expectation of $\gamma_j$ under $q$ is a weighted average of her expected transfers on her type cells in $M$. Every weight is positive and, by joint acceptance, every cell expectation is nonnegative. The transfers sum to $0$ at each state. Hence, every cell expectation is $0$, including that of $i$'s realized type.
\end{proof}

\begin{corollary}\label{cor:no_bet}
Given a common prior under misalignment, a zero-sum bet $\gamma$ and a real state $\realizedstate$, if $\realizedstate \in \Bel_i \CB (A)$ for every $i \in \Agents$, then $g_i (\realizedstate) = 0$ for every $i \in \Agents$, i.e., all agents are indifferent to the bet.
\end{corollary}

This is the argument of \citet{Sebenius_Geanakoplos_1983} applied within one agent's view, which holds even at a nonregular state. For the claim on rain, Ann's willingness to buy at $\kappa$ means that $p_\Ann \geq \kappa$, whereas Bob's willingness to sell means that $p_\Bob \leq \kappa$. Suppose each is certain that the two inequalities are common belief. Then $p_\Ann (\realizedstate) - \kappa = 0$ and $\kappa - p_\Bob (\realizedstate) = 0$. Hence, $p_\Ann (\realizedstate) = p_\Bob (\realizedstate) = \kappa$. Merely observing that both agents accept at $\kappa$ would not justify this conclusion.

In Paris, let Ann receive $1$ if it rains and pay $1$ otherwise, with the opposite transfer to Bob. Each expects a gain of $1$ and is certain that her own positive expected gain is common belief. What does Ann think Bob will do? The type of Bob she expects is certain of rain and would refuse a bet that costs him $1$ if it rains. Bob likewise expects Ann to refuse. If both signatures are needed and an agent signs only a bet she accepts, each expects no payment to be made.\footnote{In particular, the expected transfer conditional on both signatures is undefined for either agent under these beliefs.}

\begin{proposition}\label{prop:regularbet}
Given a common prior on the naive closure and a regular real state $\realizedstate$, there is no zero-sum bet $\gamma$ for which $\realizedstate \in \Bel_i \CB\{g_i > 0\}$ for every $i$.
\end{proposition}

\begin{proof}
We proceed by contradiction. Write $\realizedstate \defined (\snature, \type)$. By \Mref{prop:regularity_prior}(2), $Z \defined \bigcap_i M_i (\type_i)$ is nonempty. It is belief-closed and inherits a positive common prior by \Mref{lem:restriction}. If the stated condition held, \Mref{prop:belief_cell} would give $M_i (\type_i) \subseteq \{g_i > 0\}$ for every $i$. Averaging over each agent's type cells in $Z$ would give every transfer strictly positive expectation under the same conditional prior, although the transfers sum to $0$ at every state.
\end{proof}

A bet that both Ann and Bob would accept when Ann is certain of rain and Bob of dry weather may be quite unacceptable to Bob if he too is certain of rain.\footnote{To compare the same bet on the two spaces in \Sref{subsec:dialogue_examples}, one can extend transfers by zero outside $\Naive (\States)$. For a bet on Nature one can simply retain the transfers at each realization of Nature. Either extension preserves the expected transfer of every original type.} Suppose we have to specify the bet before we know which real types will be realized. Can we specify \emph{one} zero-sum bet from which all agents expect to gain strictly at \emph{every} real state?

Under alignment, the answer is negative. All the types represented on the naive closure are real. Hence, averaging over each agent's type cells would give every agent a positive expected transfer under the same prior. Under misalignment, the answer can be affirmative. If, in addition, we ask that each agent be certain that her own strict expected gain is common belief, we obtain an exact condition on the agents' views.

\begin{proposition}\label{prop:corebet}
Given a common prior under misalignment, the state core $\Core (\States)$ is empty if and only if there exists a zero-sum bet $\gamma$ on $\Naive (\States)$ such that at every real state $\state$ each agent $i$ has $g_i (\state) > 0$ and $\state \in \Bel_i \CB\{g_i > 0\}$.
\end{proposition}

\begin{proof}
$[\Rightarrow]$ Suppose that the core is empty. At $\state'$ give $1$ unit to each agent whose view contains $\state'$ and divide the bill equally among all agents. Formally, let $J (\state') \defined \Set{j \in \Agents | \state' \in \ADStates^j}$ and set $\gamma_i (\state') \defined \ind_{\{i \in J (\state')\}} - |J (\state')|/|\Agents|$. The transfers sum to $0$. Since $|J (\state')| \leq |\Agents| - 1$, agent $i$ receives a net transfer of at least $1/|\Agents|$ throughout her view. Every real type of $i$ gives her view probability $1$, as does every $i$-type represented there. Hence, $g_i (\state) > 0$ at every real state and $\ADStates^i \subseteq \{g_i > 0\}$. For $\state \defined (\snature, \type)$, $M_i (\type_i) \subseteq \ADStates^i$ and \Mref{prop:belief_cell} give the required higher-order belief.

%%%

\noindent $[\Leftarrow]$ Suppose that there exists a bet with the stated property. Every real type $\type_i$ occurs at some real state. By \Mref{prop:belief_cell}, $M_i (\type_i) \subseteq \{g_i > 0\}$ for every $\type_i \in \Types_i$. The union of these cells is $\ADStates^i$. Thus, $g_i$ is strictly positive throughout $\ADStates^i$. We proceed by contradiction. If the core were nonempty, it would be belief-closed and inherit a positive common prior by \Mref{lem:restriction}. Averaging each agent's expected transfer over her type cells on the core would give every agent a strictly positive expected transfer under this prior, a contradiction.
\end{proof}

The higher-order belief condition matters for this characterization. In the example at the beginning of this section, Ann and Bob each expect to gain $\sfrac{1}{4}$ at the only real type profile, with their views coinciding. Ann's view also contains a type of hers that is certain it will stay dry and would lose $\sfrac{3}{4}$ on the claim. Hence, Ann cannot be certain that her own strict expected gain is common belief.\footnote{At a given real state, $\realizedstate \in \Bel_i \CB\{g_i > 0\}$ already implies $g_i (\realizedstate) > 0$, since the expected transfer is constant for a given type. We state both requirements to make the comparison with ordinary willingness to bet explicit.}

The bet constructed in the proof of \Mref{prop:corebet} depends on the agents' views. With an empty core, an ordinary claim on the weather can also serve the same purpose, as in \Mref{ex:three_dialogue}, where the state core is empty even though the dialogue ends in agreement under every reporting rule following a surprise. Before the first round, consider a bet under which Ann sells Bob and Carol one claim each at a price of $\sfrac{3}{4}$ per claim. Each claim pays $1$ unit if it rains and $0$ otherwise. Ann values each claim at $\sfrac{2}{3}$, whereas Bob and Carol each value it at $\sfrac{5}{6}$. Ann thus expects to gain $2 (\sfrac{3}{4} - \sfrac{2}{3}) = \sfrac{1}{6}$, and each buyer expects to gain $\sfrac{5}{6} - \sfrac{3}{4} = \sfrac{1}{12}$. Each agent's valuation is constant throughout her own view. By \Mref{prop:belief_cell}, each is certain that her own strict expected gain is common belief. After the first round, however, all three value each claim at $\sfrac{2}{3}$, and neither buyer would then pay $\sfrac{3}{4}$.\footnote{Any price strictly between $\sfrac{2}{3}$ and $\sfrac{5}{6}$ would do. After the announcements, there is no price at which both a buyer and the seller strictly gain.}

Yet an empty core does not guarantee that a bet on the weather alone suffices, which is why \Mref{prop:corebet} allows transfers to depend on types. To see this, take the three supported states from \Mref{ex:coincidence} and add $\state_* \defined (\rain, a_*, b_*)$, where these two additional types are certain of rain at every order. Give all four states equal mass. At $\state_*$ each agent expects the other to report $1$. In the three-state component the types $a_1$ and $b_2$ are also certain of rain, but each expects the other agent to report $\sfrac{1}{2}$, so their second-order beliefs distinguish them from the new types. Let Ann's only real type be $a_*$, and let Bob's real types be $b_1, b_2$. Ann's view is $\{\state_*\}$ and Bob's is the three-state component, so the core is empty. At $(a_*, b_2)$ both agents assign rain probability $1$. They value a weather-contingent bet at the transfers it makes when it rains, and those transfers sum to $0$. Hence, no bet on the weather alone can give both agents a positive expected transfer\footnote{A transfer that depends on types can distinguish $a_*$ from $a_1$ even though both types give rain probability $1$. A security paying only as a function of the weather cannot do so.} at every real state.\footnote{This example also distinguishes the two questions in \Mref{thm:surprises} and \Mref{prop:robust_dialogue}. At $(a_*, b_2)$ the first reports are $(1, 1)$. Bob is surprised, whereas Ann is certain of this pair. Under \Mref{eq:report}, Bob repeats $1$, Ann is never surprised and they agree. If, instead, Bob reports $\sfrac{1}{4}$ whenever he is surprised, the second pair $(1, \sfrac{1}{4})$ surprises Ann. If Ann reports $\sfrac{3}{4}$ whenever she is surprised, the pair $(\sfrac{3}{4}, \sfrac{1}{4})$ is announced from round three on.}

%%%%%%%%%%%%%%%%%%%%%%%%%%%%%%%%%%%%%%
%%%%%%%%%%%%%%%%%%%%%%%%%%%%%%%%%%%%%%
%%%%%%%%%%%%%%%%%%%%%%%%%%%%%%%%%%%%%%
%%%%%%%%%%%%%%%%%%%%%%%%%%%%%%%%%%%%%%
%%%%%%%%%%%%%%%%%%%%%%%%%%%%%%%%%%%%%%
%%%%%%%% SECTION %%%%%%%%%%%%%%%%%%%%%
%%%%%%%%%%%%%%%%%%%%%%%%%%%%%%%%%%%%%%
%%%%%%%%%%%%%%%%%%%%%%%%%%%%%%%%%%%%%%
%%%%%%%%%%%%%%%%%%%%%%%%%%%%%%%%%%%%%%
%%%%%%%%%%%%%%%%%%%%%%%%%%%%%%%%%%%%%%
%%%%%%%%%%%%%%%%%%%%%%%%%%%%%%%%%%%%%%
\section{Agreement and Regularity}
\label{sec:discussion}

What, if anything, do the agents have to agree on for the usual arguments concerning dialogues and bets to go through? In the example of the claim on rain, Bob initially allows for either of Ann's forecasts. If he hears her report $1$, he learns enough to make him unwilling to sell. In the Paris example, Bob would also like to sell at $\sfrac{3}{4}$. He has, however, assigned probability $0$ to the only forecast that Ann will actually make. In this case, the common prior tells us what Bob expected to hear and leaves open what he will say once he hears Ann.

A natural way to exclude the latter possibility is to require that the agents assign positive probability to the types that they actually face. We have imposed this requirement, when needed, at the particular profile of types under consideration. Thus, how restrictive would it be to impose it at \emph{every} real profile?

The \emph{profile of views} is the family $(\ADStates^j)_{j \in \Agents}$, with the profile being \emph{common} if all agents have the same view and \emph{disjoint} if the views are pairwise disjoint. A third distinction concerns the types that a view attributes to its own holder: following Ann's beliefs to a type of Bob and then following his beliefs about Ann can lead to an imaginary type of Ann, with a profile being \emph{degenerate} if, for each $i$, every $i$-type appearing in $\ADStates^i$ is real for $i$. A degenerate view can still attribute imaginary types to someone else.\footnote{For example, the first row of \Sref{tab:comparison} has a common profile of views: both agents' views contain the type of Ann that is certain of dry weather, although this type is imaginary for Ann.}

\begin{proposition}\label{prop:core_regularity}
Given the profile of views $(\ADStates^j)_{j \in \Agents}$:
\begin{enumerate}[leftmargin=*,label=\arabic*)]
\item if a real state $\state$ is regular, then $\supp \typehom{i}{\state} \subseteq \Core (\States)$ for every $i \in \Agents$;

\item if every real state is regular, the profile is common;

\item if the profile is degenerate, $\Core (\States) \subseteq \States$;

\item if the profile is disjoint, $\marg_{\UTypes_j} \belhom_i (\type_i) \big(\UTypes_j \setminus \Types_j \big) = 1$ for every $i \in \Agents$, $\type_i \in \Types_i$ and $j \in \Agents \setminus \{i\}$.
\end{enumerate}
\end{proposition}

\begin{proof}
We establish the points in the order in which they are presented in the statement of the result.
\begin{enumerate}[leftmargin=*,label=\arabic*)]
\item Let a regular state $\state$ be arbitrary. For every $j$, some $\state_j \in \ADStates^j$ has the full type profile of $\state$. For every $i$, the beliefs $\typehom{i}{\state_j}$ and $\typehom{i}{\state}$ are equal, and the former has its support in the belief-closed set $\ADStates^j$. This holds for every $j$.

\item If all real states are regular, by (1) the core contains the supports of all real types. It is then a nonempty belief-closed set, so minimality of each $\ADStates^i$ makes all the views equal to the core.

\item Under degeneracy, a state in the core belongs to the view of each owner of a type at that state. All its coordinates are therefore real.

\item We proceed by contradiction. Suppose that a real type of $i$ attached positive probability to a state with a real type of $j \neq i$. This state would be in $\ADStates^i$. The support of that $j$-type would be contained both in $\ADStates^i$, by closure, and in $\ADStates^j$, by construction. Disjointness rules this out. \qedhere
\end{enumerate}
\end{proof}

These conclusions explain why we impose regularity at a real state when it is needed: making every real state regular would already force all the views to coincide.\footnote{The converse fails even under alignment: in the aligned Paris example, the views coincide, yet the pair consisting of Ann's rain type and Bob's dry-weather type is nonregular.} For a particular regular $\realizedstate$, we can compute the dialogue on the core even when $\realizedstate$ itself lies outside it. All realized beliefs are supported in the core by \Mref{prop:core_regularity}(1), so \Mref{lem:invariance} gives the same reports on this smaller space. If the profile of views is degenerate, each state in the core is real. If the views are also common, each view is the core and thus contains only real states. By \Mref{eq:naive_union}, $\Naive (\States) = \States$ and the dialogue can be computed on the real state space.

For two agents, the core is empty exactly when their views are disjoint. With three agents, each pair of views can intersect while all three have no state in common. For example, take three states at which all types are certain at every order of Nature realization $\snature^{1}$, $\snature^{2}$ or $\snature^{3}$, respectively. Admit the types corresponding to $\snature^{1}, \snature^{2}$ for the first agent, $\snature^{1}, \snature^{3}$ for the second and $\snature^{2}, \snature^{3}$ for the third. Each view contains the two states reached from its owner's real types. Each pair of views then has one state in common and none belongs to all three.

The difference between agreement in a dialogue and the absence of a mutually advantageous bet is particularly clear in \Mref{ex:three_dialogue}. Ann's view has no state in common with Bob's, so the state core is empty. Nevertheless, there is a state in Ann's view at which Bob revises his forecast from $\sfrac{5}{6}$ to $\sfrac{2}{3}$, just as he does at the actual state. Ann attributes Bob's revision to what he learns from Carol. Bob is certain of Carol's initial assessment and revises his own upon hearing Ann. Hence, they can agree on the value of the claim without agreeing on whose information led them to that valuation.\footnote{At the two profiles inferred after the first round, both weather realizations still have positive probability. Thus, agreement here involves no revelation of the weather.}

Suppose we had simply asked Ann whether she would sell at $\sfrac{3}{4}$ and Bob and Carol whether they would buy at that price. All three would have answered in the affirmative. This does not imply that any one of them is certain that their joint willingness to trade is common belief. Indeed, by \Mref{prop:no_bet}, none of them can be. In the case of two agents trading one claim, certainty on the part of both that their joint willingness to trade is common belief suffices for agreement on its value. Thus, we can obtain the agreement conclusion of \citet{Aumann_1976} even when what the agents take to be common belief is their willingness to trade at a given price.\footnote{If the state core is empty, the common prior assigns probability $0$ to the set of real states by \Mref{prop:regularity_prior}(3). A statement about willingness to bet at every real profile then has no implication for the frequency with which the different profiles occur. To predict these frequencies, one would have to specify a distribution on real profiles.}

\paragraph{Beyond Finite Spaces} Finiteness permits a prior to give every represented individual type positive probability, so that ordinary conditioning determines its belief. It also ensures that the decreasing sequence of sets consistent with a public history stabilizes. In an infinite space, each realized type can have probability $0$ under the prior, and a dialogue can keep revealing information at every finite round. If an agent has an atomless distribution over another agent's reports, every exact report has probability $0$, including reports in the support of that distribution.\footnote{For example, if the first report is uniformly distributed on $[0, 1]$, every nonempty open subinterval has positive probability. Observing an exact report and observing a report rounded to two decimal places are then quite different conditioning problems.} Results on almost-sure convergence of communicated conditional expectations (such as \cite{Nielsen_1984}) and on common priors in compact or countable spaces (such as \cite{Hellman_2011,Hellman_2014}) suggest a different question: supposing the prior gives positive probability to the set of real states and the types' beliefs agree almost surely with its regular conditional probabilities, under what additional conditions do the forecasts converge to the same limit for almost every real state under that prior? Even an affirmative answer would leave open what the agents report at the real states of the Paris example, where the entire set of real states is null.

\appendix
%%%%%%%%%%%%%%%%%%%%%%%%%%%%%%%%%%%%%%
%%%%%%%%%%%%%%%%%%%%%%%%%%%%%%%%%%%%%%
%%%%%%%%%%%%%%%%%%%%%%%%%%%%%%%%%%%%%%
%%%%%%%%%%%%%%%%%%%%%%%%%%%%%%%%%%%%%%
%%%%%%%%%%%%%%%%%%%%%%%%%%%%%%%%%%%%%%
%%%%%%%% SECTION %%%%%%%%%%%%%%%%%%%%%
%%%%%%%%%%%%%%%%%%%%%%%%%%%%%%%%%%%%%%
%%%%%%%%%%%%%%%%%%%%%%%%%%%%%%%%%%%%%%
%%%%%%%%%%%%%%%%%%%%%%%%%%%%%%%%%%%%%%
%%%%%%%%%%%%%%%%%%%%%%%%%%%%%%%%%%%%%%
%%%%%%%%%%%%%%%%%%%%%%%%%%%%%%%%%%%%%%
\section{Regularity and Agreement for Different Profiles of Views}\label{sec:taxonomy_examples}

Unless stated otherwise, we use the reporting convention in \Mref{eq:report}. The examples below separate two questions about rain forecasts. Does the shape of the views rule out regularity at some real states? And at a real state that is nonregular, can the agents nevertheless end up agreeing? 

\Sref{tab:agreement} groups examples by the distinctions in \Sref{sec:discussion}. The third column gives instances of persistent disagreement under a positive common prior. The last column gives nonregular profiles that end in agreement and indicates which examples admit such a prior. The last row treats an empty core, a condition that can occur in more than one of the preceding configurations.\footnote{The last two columns concern particular profiles of types. Thus, different entries in a row can refer to different profiles even within the same model.}

\begin{table}[htbp]
\centering
\small
\begin{tabularx}{\linewidth}{@{}L{.225\linewidth} L{.20\linewidth} Y L{.205\linewidth}@{}}
\toprule
Profile of views & Regular real profiles & Persistent disagreement with a positive common prior & Agreement at a nonregular profile\\
\midrule
Degenerate, common & Can all be regular & Aligned Paris example, $(a_\rain, b_\sun)$ & Case (i)\\
Nondegenerate, common & Can all be regular & Three-state example in \Sref{tab:comparison} & \Mref{ex:coincidence}, with prior\\
Degenerate, non-common & Some can be regular, never all & Three components, $(a_2, b_3)$ & Case (ii)\\
Nondegenerate, non-common & Some can be regular, never all & Four states, $(a_1, b_0)$ & Case (iii)\\
\addlinespace
Empty core & None & Original Paris example, every real profile & \Mref{ex:three_dialogue} and end of \Sref{sec:bets}, with prior, or case (iv)\\
\bottomrule
\end{tabularx}

\caption{Regularity and possible dialogue outcomes. Cases (i)--(iv) do not admit a positive common prior.}\label{tab:agreement}
\end{table}

\paragraph{Positive Common Priors} To obtain common, degenerate views with every real state regular, take $a_\rain$ and $b_\rain$ as the only real types and put all prior mass on $\state_\rain$. Both views then equal $\{\state_\rain\}$. In the aligned Paris example the views are still common and degenerate, but $(a_\rain, b_\sun)$ has prior probability $0$ and produces persistent disagreement. For common, nondegenerate views, compare the first and third rows of \Sref{tab:comparison}. In the first row the only real pair has positive probability. In the third row the only real pair has zero probability and its forecasts remain different. In each case the common view contains an imaginary type of Ann.\footnote{Regularity concerns only the profile of types. For a fixed profile, changing the realization of Nature changes neither regularity nor the reports about rain.}

For a degenerate non-common profile, use three disjoint components. The first is a singleton with common certainty of rain, types $(a_1, b_1)$. The second has types $(a_2, b_2)$ at both weather states, with both agents assigning probability $\sfrac{1}{2}$ to rain and common certainty of these beliefs. The third is a singleton with common certainty of no rain, types $(a_3, b_3)$. Put prior mass $\sfrac{1}{3}$ on each singleton and $\sfrac{1}{6}$ on each of the two states of the middle component. Let $\Types_\Ann \defined \{a_1, a_2\}$ and $\Types_\Bob \defined \{b_1, b_3\}$. Ann's view contains the first two components, and Bob's contains the first and third. The realized pair $(a_1, b_1)$ is regular because the first component gives it positive prior mass. At $(a_2, b_3)$ the repeatedly announced pair is $(\sfrac{1}{2}, 0)$. Ann expected Bob to report $\sfrac{1}{2}$ and Bob expected Ann to report $0$. At $(a_1, b_3)$ they repeat $(1, 0)$, and at $(a_2, b_1)$ they repeat $(\sfrac{1}{2}, 1)$. In each of the three nonregular pairs, both types had expected the other's report to equal their own.\footnote{At the regular pair both are certain of rain. The second component can occur in Ann's reasoning even though Bob cannot have type $b_2$.}

For a nondegenerate non-common profile, take the three states of \Mref{ex:coincidence}. Adjoin a singleton $(\sun, a_0, b_0)$ with common certainty of no rain. Give all four states equal prior mass and let $\Types_\Ann \defined \{a_1\}$ and $\Types_\Bob \defined \{b_1, b_0\}$. Ann's view consists of the original three states and Bob's of all four. Thus, the core is Ann's view, in which her imaginary type $a_2$ occurs. At the regular pair $(a_1, b_1)$, Bob revises from $\sfrac{1}{2}$ to $1$ upon hearing Ann report $1$. At $(a_1, b_0)$, the first reports $(1, 0)$ surprise both agents and are repeated.

\paragraph{Agreement Examples without a Positive Common Prior} For cases (i)--(iv) of \Sref{tab:agreement} we specify the types' beliefs directly in \Sref{tab:noprior}. Each column describes one type's belief about Nature and the other agent. An entry $(\snature, \type_{-i})$ gives that pair probability $1$. Two pairs in braces receive probability $\sfrac{1}{2}$ each. As before, each agent is certain of her own type. Each row describes a different interaction.\footnote{The labels in different rows are local to the row. For example, $a_1$ in (i) is certain that Bob gives rain probability $1$, whereas $a_1$ in (ii) is certain that he gives it probability $0$.}

\begin{table}[htbp]
\centering
\small
\begin{tabular}{@{}c c c l l@{}}
\toprule
Case & $a_1$ & $a_2$ & $b_1$ & $b_2$\\
\midrule
(i) & $(\rain, b_1)$ & $(\rain, b_2)$ & $(\rain, a_1)$ & $(\sun, a_2)$\\
(ii) & $(\rain, b_1)$ & $(\rain, b_2)$ & $(\sun, a_1)$ & $(\rain, a_2)$\\
(iii) & $(\rain, b_1)$ & $(\sun, b_1)$ & $\{(\rain, a_2), (\sun, a_1)\}$ & $(\rain, a_1)$\\
(iv) & $(\rain, b_1)$ & $\{(\rain, b_2), (\sun, b_2)\}$ & $(\rain, a_1)$ & $(\rain, a_2)$\\
\bottomrule
\end{tabular}
\caption{Beliefs in the four agreement examples.}\label{tab:noprior}
\end{table}

In case (i) all four types are real, and the realized pair is $(a_2, b_1)$. Ann expects a report of $0$ from $b_2$ and Bob a report of $1$ from $a_1$. In cases (ii) and (iii) let $\Types_\Ann \defined \{a_1\}$ and $\Types_\Bob \defined \{b_1, b_2\}$ and take the pair $(a_1, b_2)$. In (ii) Ann expects $0$ from Bob and in (iii) she expects $\sfrac{1}{2}$. Bob expects $1$ from Ann in both cases. Finally, in (iv) only $a_1$ and $b_2$ are real. Ann expects $1$ from Bob, while Bob expects $\sfrac{1}{2}$ from Ann.

At each of these pairs, both agents are certain of rain. Conditioning on a history of positive probability preserves this certainty. After a surprise, each repeats her previous report by \Mref{eq:report}. Thus, both report $1$ in every round. In (iv), Bob hears Ann give the very forecast he gives himself. Yet no state in his view accounts for her report, so his updated information set in that view is empty.\footnote{Under an alternative reporting rule, agreement in the first round alone does not necessarily lead to agreement in the second. In case (iv), Bob could report $\sfrac{1}{2}$ after the surprise while Ann continues to report $1$.}

The incompatible beliefs in each row also show why these four examples lack a positive common prior. In (i) the types $a_2, b_2$ require positive mass on incompatible weather states at their pair. In (ii) the same conflict occurs at $(a_1, b_1)$. In (iii) $b_2$ requires positive mass on $(\rain, a_1, b_2)$, whereas $a_1$ rules out that state. In (iv) $a_2$ requires positive mass on $(\sun, a_2, b_2)$, whereas $b_2$ rules it out. \Mref{ex:coincidence} gives the corresponding possibility under a positive common prior. Both agents there agree from the first round on, and each had assigned probability $0$ to the first report of the other.

%%%%%%%%%%%%%%%%%%%%%%%%%%%%%%%%%%%%%%
%%%%%%%%%%%%%%%%%%%%%%%%%%%%%%%%%%%%%%
%%%%%%%%%%%%%%%%%%%%%%%%%%%%%%%%%%%%%%
%%%%%%%%%%%%%%%%%%%%%%%%%%%%%%%%%%%%%%
%%%%%%%%%%%%%%%%%%%%%%%%%%%%%%%%%%%%%%
%%%%%%%%%%%%%%%%%%%%%%%%%%%%%%%%%%%%%%
%%%%%%%%%%%%%%%%%%%%%%%%%%%%%%%%%%%%%%
%%%%%%%%%%%%%%%%%%%%%%%%%%%%%%%%%%%%%%
%%%%%%%%%%%%%%%%%%%%%%%%%%%%%%%%%%%%%%
%%% BIBLIOGRAPHY
%%%%%%%%%%%%%%%%%%%%%%%%%%%%%%%%%%%%%%
%%%%%%%%%%%%%%%%%%%%%%%%%%%%%%%%%%%%%%
%%%%%%%%%%%%%%%%%%%%%%%%%%%%%%%%%%%%%%
%%%%%%%%%%%%%%%%%%%%%%%%%%%%%%%%%%%%%%
%%%%%%%%%%%%%%%%%%%%%%%%%%%%%%%%%%%%%%
%%%%%%%%%%%%%%%%%%%%%%%%%%%%%%%%%%%%%%
%%%%%%%%%%%%%%%%%%%%%%%%%%%%%%%%%%%%%%
%%%%%%%%%%%%%%%%%%%%%%%%%%%%%%%%%%%%%%
%%%%%%%%%%%%%%%%%%%%%%%%%%%%%%%%%%%%%%
\phantomsection\addcontentsline{toc}{section}{References}
\hypersetup{linkcolor=green!50!black}

\end{document}